\documentclass[prd,twocolumn,amsmath,amssymb]{revtex4-1}
\usepackage{amsmath,amssymb}
\usepackage{tikz}
\usetikzlibrary{arrows.meta}
\usepackage[colorlinks=true,allcolors=blue]{hyperref}
\usepackage{enumitem}
\usepackage{booktabs}
\newcommand{\nls}{NL$\sigma$M\ }

\newcommand{\T}{\mathbb{T}}
\newcommand{\Tr}{\operatorname{Tr}}
\newcommand{\cx}[1]{\node at #1 {\footnotesize$\times$};}
\begin{document}
\title{Roadmap for proving the
Yang--Mills gap with the Tensor Renormalization Group}
\author{Yannick Meurice}
\affiliation{Department of Physics and Astronomy, The University of Iowa, Iowa City, IA 52242, USA }

 \date{\today}


\begin{abstract}
We show that the Tensor Renormalization Group (TRG) approach to
lattice gauge theory provides a conceptual framework that physicists and mathematicians can use to attempt to prove rigorously
the existence (or absence) of an energy gap in the infinite volume and continuum
limit of specific lattice models. We outline a roadmap, starting with basic aspects: convergence of sums over representations, regularity and analyticity
in couplings and sources, existence of a transfer matrix acting on a Hilbert space, and
limits where the gap is obvious. Showing that the gap is maintained at
arbitrarily small coupling and infinite volume, and that a continuum limit can be reached, is a more
difficult task which involves renormalization---a task that the TRG is designed to handle. 
The fact that the TRG has an exact coarse graining  and that it controllably connects the standard path integral with the Hamiltonian approach suggests that numerical experiments can be made with truncated forms of the transfer matrix to guide more rigorous work regarding the low energy eigenstates. 
The TRG allows the calculation of the partition function at complex $\beta$. We explain that the presence of a gap could be established by showing that the zeros of the partition function do not pinch the real axis when the volume becomes infinite. 
As a first practical step, we suggest numerical tests for the 2D O(3) model using the TRG to follow the gap from low $\beta$ into the crossover region and possibly larger $\beta$. 
In this process, we can locate Fisher zeros and test that their behavior at large $L$ follows the asymptotic-freedom scaling: a spacing $\ln(2)/2\pi$ in the real part of the zero when $L$ is doubled and convergence towards a constant nonzero imaginary part.
\end{abstract}
\maketitle

{\it The Yang--Mills gap problem}. Lattice gauge theory is an essential tool to extract reliable numerical
predictions regarding the properties of strongly interacting
particles. In the simplified limit where the quark degrees of freedom decouple,
we are left with a pure gauge model which is widely believed to be gapped.
One of the Millennium Prize Problems of the Clay Mathematics Institute is to prove
rigorously that non-Abelian pure gauge theories are gapped ~\cite{JaffeWitten:2000}.
This is a great mathematical challenge but can something new be learned from this attempt by lattice gauge theorists?
An interesting by-product could be the development of new numerical methods where renormalization can be handled more firmly. 
This could also  provide a better understanding of the way the gap can be reduced or closed by adding enough fermionic matter as done in explorations of models possibly relevant for Higgs compositeness
\cite{Deuzeman:2008sc,Shamir:2008pb,
Jin:2009mc,Hasenfratz:2010fi,Jin:2011eon,Fodor:2011tu,Appelquist:2011dp,Deuzeman:2011pa,Aoki:2012eq,Kuti:2014epa,DeGrand:2015zxa,Hasenfratz:2024fad,LatKMI:2025kti,Fodor:2017gtj,klinger2026phasestructuremasslessmanyflavour,Saleh:2026qxh}.

{\it Progress with agentic AI and functional programming}. These recent developments have opened the possibility of
making fast progress on the Yang--Mills gap problem.
The Yang--Mills group (document prepared by M.~R.~Douglas, A.~Jaffe, R.~Nissim
and F.~Rajasekaran) assessed the Lean code submitted by OpenAI on 28~October
2026~\cite{OpenAI:2026YMSubmission}; the assessment is dated
10~November~2026~\cite{YMGroup:2026Assessment1}. The initial assessment  is that 
``In the group's judgment, the submission proves that a
relativistic QFT satisfying the Wightman axioms can be constructed as a scaling
limit of four-dimensional Wilson lattice gauge theory for any simple compact
gauge group. It does \emph{not} prove that the infinite-volume limit is unique,
nor that there is a mass gap". 
The OpenAI work uses the Wilson lattice formulation as a starting point, and makes use of the work of Ba\l{}aban  on the non-abelian
ultraviolet problem~\cite{Balaban:1987,Balaban:1989} to deal with the continuum limit. 

{\it A Renormalization Group  approach?} In a recent review article on the Yang--Mills Millennium problem \cite{Douglas:2026ssj}, M. Douglas suggested that ``Conceivably, the Tensor Renormalization Group will be adequate [to prove the existence of a gap], especially if it can accommodate duality arguments." 
In the following, we argue that the Tensor Renormalization Group (TRG), originally developed in condensed matter \cite{LevinNave:2007,Xie:2009zzd,Xie:2012HOTRG,EvenblyVidal:2015,YangGuWen:2017} and then applied to lattice gauge theory \cite{Liu:2013PRD,Shimizu:2017onf,Kadoh:2018tis,Sakai:2017jwp,Asaduzzaman:2019mtx,Bloch:2021mjw,Butt:2019uul,Meurice:2022RMP,Akiyama:2024ush,Akiyama:2024qgv,Samberger:2025hsr}, provides an
alternative framework for attempting to prove the existence of a gap using numerical TRG as a guide.  This reformulation involves two types of duality (Pontryagin and geometrical) \cite{Meurice:2022RMP} and was in part motivated by the work of Tomboulis \cite{Tomboulis:2007pos}. Recently, significant progress has been made with numerical methods \cite{Naravane:2026JHEP,KuwaharaTsuchiya:2022,YosprakobOkunishi:2025,MaedaTanizaki:2025,Akiyama:2026Twisted,Akiyama:2026yhn} and this could be used to try to get a better mathematical control on errors. 

{\it Outlook}. In the following, we start with the conventional lattice formulation of nonlinear sigma models (NL$\sigma$M) and
pure gauge theories and recall that the TRG provides an exact
reformulation that can be used to define a discrete transfer matrix with suitable mathematical properties and an obvious mass gap in 
strong coupling limits. The main challenge is then to use this transfer matrix to define the continuum limit at infinite volume and to control the gap in the process. The main advantage of our specific approach is that it seems possible to use truncations and coarse graining in order to approximately reproduce the lattice spacing scaling obtained in the weak coupling limit. Preliminary studies \cite{SA} indicate that this can be done for the O(3) \nls with modest computational resources. 
Recent progress in gauge theories in 3  and 4 Euclidean dimensions
\cite{Naravane:2026JHEP,KuwaharaTsuchiya:2022,YosprakobOkunishi:2025,MaedaTanizaki:2025,Akiyama:2026Twisted} indicates that the numerical study of $SU(2)$ pure gauge theory could become feasible in the near future. 
One could then attempt to control the errors made in these approximations to get a more rigorous control of the gap. 

{\it OS axioms}. A complete mathematical proof \cite{JaffeWitten:2000,Douglas:2026ssj} involves showing that the Osterwalder--Schrader (OS) or Glimm--Jaffe axioms are satisfied. They are listed as 
OS0 (Analyticity), OS1 (Regularity), OS2 (Euclidean invariance), OS3 (Reflection positivity) and OS4 (Ergodicity). For more details see the original articles 
\cite{OS:1973,OS:1975,OsterwalderSeiler:1978,Seiler:1982,GlimmJaffe:1987} and their recent use in the new AI context \cite{Douglas:2026ssj,Douglas:2026FormalQFT,YMGroup:2026Assessment1}. In the following, we try to stay close to Refs. \cite{Luscher:1976ms,GlimmJaffe:1987} for the formulation of the axioms.

{\it Lattice models}.  The starting point of the TRG approach is the standard lattice gauge theory
formulation. In the following we only consider square and  (hyper)cubic lattices. 
We focus on situations where the field
integrations are compact and the interactions on links or plaquettes can be
expanded in characters with discrete labels. 
For the purpose of self-containedness, we write the actions explicitly. 
The simplest examples are the \nls with action
\begin{equation}
\label{eq:nlsm}
S_{{\rm NL }\sigma {\rm M}} = -\beta \sum_{x,\mu}(\vec{\sigma}_{x+\hat{\mu}}\cdot \vec{\sigma}_x).
\end{equation}
where $x$ are lattice sites, $\hat{\mu}$ unit lattice vectors in positive directions and $\vec{\sigma}_x$ unit vectors located at each site. Our current goal is to deal with pure gauge models with Wilson action
\begin{equation}
\label{eq:wilsonaction}
S_{\text{Wilson}} = \beta_{pl.}\sum_{\langle x,\mu \nu \rangle}\left[ 1-\frac{1}{2N}\Tr \left[ {\bf U}_{x,\mu \nu} + \text{h.c.} \right]\right],
\end{equation}
with the plaquette gauge element
\begin{equation}
{\bf U}_{x,\mu \nu}={\bf U}_{x,\mu}{\bf U}_{x+\hat{\mu},\nu}{\bf U}_{x+\hat{\nu},\mu}^\dagger{\bf U}_{x,\nu}^\dagger, 
\end{equation}
and ${\bf U}_{x,\mu}$ $SU(N)$ matrices or $U(1)$ phases located on links between $x$ and $x+\hat{\mu}$.

{\it From partition functions to tensor networks}. Starting with the Euclidean path integral with the actions described above, we can expand the Boltzmann weights in terms of characters and perform the field integration exactly using orthogonality relations \cite{Liu:2013PRD,Meurice:2022RMP}.
Note that for gauge theory, the complete integration over the
gauge fields provides a result that is manifestly gauge invariant.
The simplest examples are $O(2)$
\nls  and $U(1)$ pure gauge theories, where the interactions on
links and plaquettes, respectively, can be expanded in Fourier series. The coefficients are modified Bessel functions $I_n(\beta)$. 
Similarly, the link interactions of the $O(3)$ \nls can be
expanded using spherical harmonics, and the plaquette interactions of an $SU(2)$
gauge theory can be expanded in terms of characters labelled by 
$\ell=0,\tfrac12,1,\dots$ Using the decomposition of products of representations in terms of irreducible
ones and orthogonality relations, we can integrate over the fields and replace
the integrals by discrete sums over representations. Schematically,
\begin{equation}
Z=\int[\mathcal{D}\,\text{Fields}]\;e^{-S[\text{Fields},\,\beta]}
=
\Tr\Big(\prod \text{Tensors}\Big),
\label{eq:ztot}
\end{equation}
where $\beta$ appears in front of the link or plaquette terms, as in
statistical mechanics. See \cite{Liu:2013PRD,Meurice:2022RMP} for explicit forms for spin and gauge models. 

{\it Equivalence between the two formulations}. The equality between the two formulations in Eq. (\ref{eq:ztot})  
involves infinite sums over representations when
continuous fields are present. The convergence of the sums needs to be proven in
order to state that the two expressions are identical (say, as functions of
$\beta\propto 1/g^2$). We believe that the convergence can be established easily
for small $\beta$, but the convergence for $\beta\to\infty$ may require special
care. The character expansions of the $O(3)$ NL$\sigma$M and the $SU(2)$ gauge theory
involve modified spherical Bessel functions of the first kind and modified Bessel
functions of the first kind, respectively, which are entire functions of
$\beta$, and we can get thermodynamical quantities by taking derivatives with
respect to $\beta$.


{\it External sources}. It is convenient to calculate correlations by taking derivatives with respect to external sources. These  can be introduced in the framework used before. For definiteness, we focus on $O(3)$ NL$\sigma$M and $SU(2)$ gauge theory, and discuss them  separately. 
For the $O(3)$ model we insert
\begin{equation}
\prod_x e^{J_x\,\vec \sigma_x\cdot\vec \sigma_{J_x}} .
\end{equation}
with $\vec \sigma_{J_x}$ a unit vector, in the path integral.
These terms have the same form as the original $e^{\beta\,\vec \sigma_x\cdot\vec \sigma_{x+\hat\mu}}$
and can be expressed in terms of spherical harmonics. However, $\vec \sigma{J_x}$
contains angles which are not integrated over. Derivatives with respect to
$J_x\vec \sigma_{J_x}$ can be used to insert $\vec \sigma_x$ in the path integral.
For $SU(2)$ LGT, we can introduce local couplings to individual
plaquettes by introducing local variations 
$\beta_{pl}\;\to\;\beta_{pl}+\delta\beta_{pl}.$
By taking derivatives with respect to the local $\delta\beta_{pl}$, we can insert
specific plaquettes in the path integral.
In both cases the entire-function properties extend to functions of the local sources.

{\it Analyticity and regularity}. In summary, we have constructed partition functions with external
sources attached to sites or plaquettes as products of contracted tensors. The
individual terms are products of entire functions with growth not faster than
exponential. These expressions may be used to prove analyticity (OS0) and
regularity (OS1) as in the Osterwalder--Schrader or Glimm--Jaffe axioms.
At this point we are working at finite volume and finite $\beta$. The
restoration of the Euclidean symmetries at infinite volume and infinite $\beta$
is an additional step (OS2) that is part of the continuum limit discussed later.

{\it Transfer matrix}.
For the spin models in $D$ Euclidean space-time dimensions, the tensor network on the r. h. s. of Eq. (\ref{eq:ztot}) 
is a (hyper)cubic lattice constructed out of the local tensors, each with $2D$ legs. This is illustrated below where $\times$ means contraction:
\begin{center}
\begin{tikzpicture}[thick]
  \node at (-1.6,0.5) {$D=2$};
  \draw (-0.4,0.5)--(0.4,0.5); \draw (0,0.1)--(0,0.9); \fill (0,0.5) circle (1.5pt);
  \draw[->] (0.8,0.5)--(1.5,0.5);
  \begin{scope}[shift={(2.2,0)}]
    \foreach \x in {0,1.2}{\foreach \y in {0,1}{
      \fill (\x,\y) circle (1.5pt);
      \draw (\x-0.3,\y)--(\x+0.3,\y); \draw (\x,\y-0.3)--(\x,\y+0.3);}}
    \draw (0.3,0)--(0.9,0); \draw (0.3,1)--(0.9,1);
    \draw (0,0.3)--(0,0.7); \draw (1.2,0.3)--(1.2,0.7);
    \cx{(0.6,0)} \cx{(0.6,1)} \cx{(0,0.5)} \cx{(1.2,0.5)}
  \end{scope}
  \begin{scope}[shift={(0,-2.6)}]
    \node at (-1.6,0.5) {$D=3$};
    \draw (-0.4,0.5)--(0.4,0.5); \draw (0,0.1)--(0,0.9);
    \draw (-0.25,0.25)--(0.25,0.75); \fill (0,0.5) circle (1.5pt);
    \draw[->] (0.8,0.5)--(1.5,0.5);
    \begin{scope}[shift={(2.2,0)}]
      \foreach \x in {0,1.2}{\foreach \y in {0,1}{\foreach \z in {0,1}{
        \pgfmathsetmacro{\px}{\x+0.5*\z}\pgfmathsetmacro{\py}{\y+0.4*\z}
        \fill (\px,\py) circle (1.5pt);}}}
      \foreach \y in {0,1}{\foreach \z in {0,1}{
        \pgfmathsetmacro{\py}{\y+0.4*\z}\pgfmathsetmacro{\ox}{0.5*\z}
        \draw (\ox-0.3,\py)--(\ox+1.5,\py); \cx{(\ox+0.6,\py)}}}
      \foreach \x in {0,1.2}{\foreach \z in {0,1}{
        \pgfmathsetmacro{\px}{\x+0.5*\z}\pgfmathsetmacro{\oy}{0.4*\z}
        \draw (\px,\oy-0.3)--(\px,\oy+1.3); \cx{(\px,\oy+0.5)}}}
      \foreach \x in {0,1.2}{\foreach \y in {0,1}{
        \draw (\x-0.2,\y-0.16)--(\x+0.7,\y+0.56); \cx{(\x+0.25,\y+0.2)}}}
    \end{scope}
  \end{scope}
\end{tikzpicture}
\end{center}
For the gauge theory we have alternate electric and magnetic ``layers''
involving $A$ and $B$ tensors. For $D=3$ it has a ``lasagna'' picture
(see Ref.~\cite{Meurice:2020PRD}). In general,  the $A$ and $B$ tensors can be recombined as in the
spin case but with an asymmetric construction (see Ref.~\cite{Liu:2013PRD}).
Using this graphical representation, we can single out a Euclidean time
direction and, assuming periodic
boundary conditions in the time direction,  write
\begin{equation}
Z=\Tr\big(\T^{N_\tau}\big),
\end{equation}
where $N_\tau$ is the number of sites in the time direction.

{\it Hilbert space and boundary conditions}. The transfer matrix has the standard form of a matrix product operator (MPO) and can be multiplied by contracting the time links. This is illustrated below for $D=2$ where the contraction $\times$ means the sum over representations:
\begin{center}
\begin{tikzpicture}[thick]
  \node at (-1,0.5) {$\T^2\;\to$};
  \draw (0,0)--(4.4,0); \draw (0,1)--(4.4,1);
  \foreach \x in {0.2,1.2,2.2,3.2,4.2}{
    \draw (\x,-0.5)--(\x,1.5); \cx{(\x,0.5)}}
\end{tikzpicture}
\end{center}
This picture automatically provides an ``electric'' Hilbert space between the
time slices. Each vertical leg carries an infinite set of discrete indices
associated with all the representations of $O(3)$ for the \nls and $SU(2)$
for the gauge theory. The Hilbert space is the spatial tensor product of
these individual legs. Open or periodic boundary conditions in space can be taken by 
setting the first and last horizontal links to the trivial representation $\ell =0$ or by contracting them periodically, respectively.

\begin{figure}[h]
\centering
\includegraphics[width=8cm]{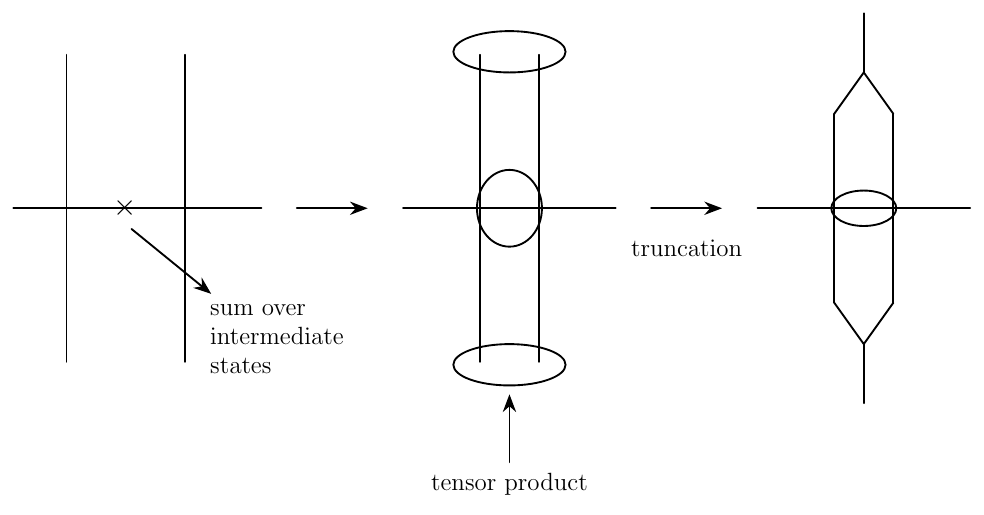}
\caption{Graphical representation of the coarse-graining for the transfer matrix.}
\label{fig:svd}
\end{figure}

{\it Positivity and ergodicity}. 
The calculation of the partition function and average observables has been reduced to the calculation
of the eigenvalues and eigenvectors of $\T$. In the following we denote the eigenvalues of $\T$ as $\lambda_j$. If $\lambda_0 > \lambda_1$ are the two largest eigenvalues of $\T$, and if $\lambda_0$  is non-degenerate, we define the mass gap $m$ as 
\begin{equation}
\label{eq:gap}
m_{gap} =-\ln(\lambda_1/\lambda_0).
\end{equation}
For gapped systems,  we want to show that all the eigenvalues are positive (OS3) and that there is a unique largest eigenvalue (OS4). At strong coupling, in other words small enough $\beta$, this is an easy task. The largest eigenvalues correspond to the lowest values of $\ell$. The case of 2D O(3) is discussed explicitly below. In general, we can use a truncated Hilbert space
\begin{equation}
\mathfrak{H}\simeq \bigotimes_{\bf x}\,\oplus_{\ell=0}^{\ell_{max}}|\ell,m\rangle_{\bf x},
\end{equation}
with ${\bf x}$ labeling spatial sites on a time slice, and study numerically, at small spatial volume,  the accuracy of successive $\ell_{max}$ truncations when $\beta$ increases. 
When the volume increases, this becomes a very difficult problem. 
Partial coarse graining followed by SVDs can be used iteratively
in a spatial translation-invariant way and reduce the size of the transfer matrix. This is illustrated schematically in Fig. \ref{fig:svd}. 
If this procedure can be repeated controllably, this provides a way to handle exponentially large systems. Multiple iterations may be challenging and entanglement considerations may play an important 
role in the discussion. 

{\it Positivity and gap at strong coupling}. 
For small values of $\beta$, it is not difficult to calculate the low energy spectrum. First we distinguish vertical (on time links, or space-time plaquettes) and horizontal (on space links, or space-space plaquettes) interactions. If we set the horizontal interactions to zero, the transfer matrix becomes diagonal and the spectrum can be calculated.  
For  the \nls, we have decoupled rotors attached to sites. The ground state is then when all the rotors are in their site ground state
and degenerate excited states (starting with single site triplets) which are gapped. 
For gauge models, if space-space plaquettes are neglected, we have the electric Hamiltonian with the Gauss's law constraint. Again the ground state corresponds to all electric fields being zero and gapped excited states are created by plaquette or Wilson loop operators. We can then turn back on the horizontal interactions perturbatively and restore the space-time isotropy. As an example discussed in the Appendix, we can calculate the gap up to order $\beta^2$ in the isotropic $\beta$  for the 2D O(3) model with result:
\begin{equation}
\label{eq:sc}
m_{gap}\simeq -\ln\frac{\beta}{3} -\frac{2}{3}\beta+\frac{1}{15}\beta^2\dots .
\end{equation}

{\it Continuum limit with asymptotic freedom}. 
For $SU(2)$ pure gauge theory with $\beta=4/g^2$, the
two-loop relation between the lattice spacing $a$, a physical scale
$\Lambda$ and $\beta$ is \cite{Smit2002},
\begin{equation}
a\Lambda=\left(\frac{6\pi^2\beta}{11}\right)^{51/121}
\exp\!\left(-\frac{3\pi^2}{11}\,\beta\right).
\label{eq:su2-2loop}
\end{equation}
The lattice spacing therefore becomes exponentially small when $\beta$ increases,
and an exponentially large number of sites is needed to keep a physical
volume constant. Doubling $a$ corresponds to lowering $\beta$ by
$\frac{11}{3\pi^2}\ln2\simeq0.257$.
In lattice QCD flavor physics calculations, the linear lattice sizes are of order 100. Calculations are
performed at different values of $\beta$ such that the lattice spacing is
small enough for the physics goals. Slightly different values of $\beta$ are
used in order to estimate the changes. The lattice-spacing effects in physical
quantities are parametrized using polynomials in $a$, and the continuum limit
is obtained by taking $a\to0$ in these formulas. For a specific example, see
Sec. III of Bailey et al. \cite{Bailey2015}. It is thus possible to get accurate physical results without using very small lattice spacings. 
On the other hand, large correlation lengths at large $\beta$ have been explored numerically \cite{Wolff1990,Caracciolo1995} for the 2D O(3) \nls. 
An AI-generated preprint released by OpenAI with a Lean formalization \cite{OpenAI2026On} offers a proof of the gap for arbitrary $\beta$ for 
2D O(N) model with $N\ge3$ as conjectured by Polyakov \cite{Polyakov1975}.
See also Ref. \cite{DingHuangYang2026} for a different proof and \cite{Pei2026} for the anisotropic case. 

\begin{figure}[tbp]
\centering
\includegraphics[width=8cm]{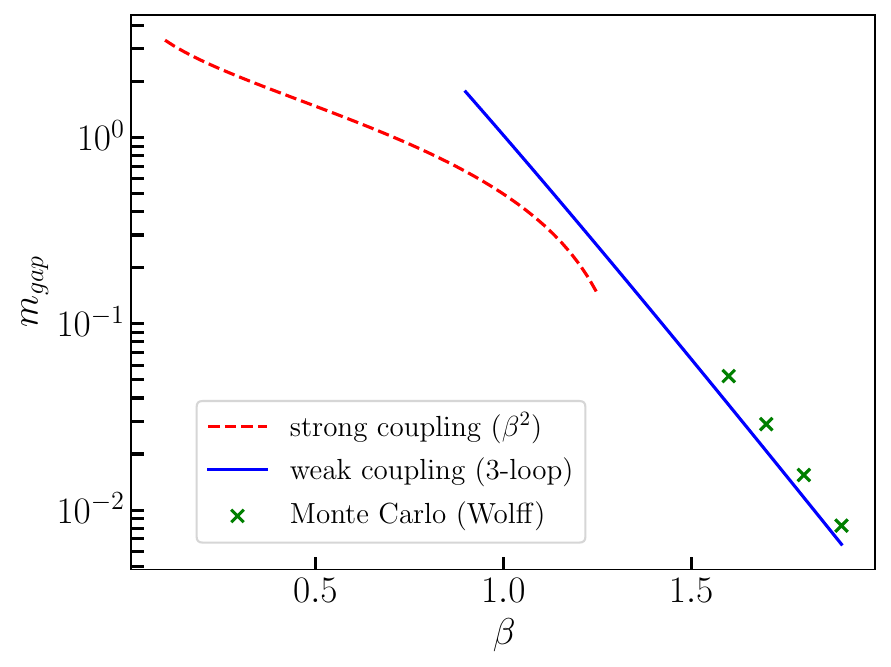}
\caption{Existing estimates for $m_{gap}=-\ln(\lambda_1/\lambda_0)$ for the 2D $O(3)$ model. Crosses: Monte Carlo of Ref.~\cite{Wolff1990}.
Dashed line: strong coupling up  to $O(\beta^2)$;  Solid line: three-loop asymptotic freedom result with
the exact mass gap~\cite{HMN1990} and  no free parameter.}
\label{fig:b1}
\end{figure}

{\it 2D O(3) gap from transfer matrix}. 
TRG methods have been developed for the 2D O(3) model \cite{Liu:2013PRD,Unmuth-Yockey:2014afa,Bruckmann:2016txt,Luo:2024lbh}. 
In order to estimate the gap, we need to calculate the two largest eigenvalues of $\T$. Numerical calculations on a spatial ring with $L=32$ sites, a truncation $\ell _{max}=3$ and bond dimension varied between 32 and 96 are under progress and will be reported in a separate publication \cite{SA}. Known expansions and existing Monte Carlo data are shown in Fig. \ref{fig:b1}. We expect the TRG estimates for $L=32$ to provide reasonable estimates up to $\beta=1.4$ where the correlation length is not too large compared to the size of the system. For $\beta=1.5$, the correlation length is about one third of $L=32$ and $L=64$ should be considered.  The gap can also be estimated by calculating  zero-momentum spin--spin correlators at increasing Euclidean time separation $\tau$ and fitting the results with  $A\cosh\!\big(m\,(\tau-L/2)\big)$. Results from Table 1 in \cite{Wolff1990} obtained with Monte Carlo are shown in Fig. \ref{fig:b1}. More details about Fig. \ref{fig:b1} are provided in the Appendix.

{\it Tomboulis picture and its complexification}. 
More than 20 years ago \cite{Tomboulis:2003short}, Tomboulis suggested constructing approximate decimation schemes in pure 4D $SU(N)$ gauge theories that are expected to connect short and long distances without encountering a nontrivial fixed point. Later, attempts were made to use the Migdal--Kadanoff approximation \cite{Tomboulis:2004rg, Tomboulis2007,Tomboulis:2007pos,Tomboulis:2009mpla}
 to bound the exact partition function from above and below.   
 In Ref. \cite{Ito:2008further}, Ito and Seiler argued about the validity of an inequality and pointed out that the Migdal--Kadanoff
renormalization-group recursion used in Ref. \cite{Tomboulis2007}
cannot distinguish $U(1)$ from $SU(N)$. In Ref. \cite{Denbleyker:2010boundary}, we proposed a complexification of the Tomboulis picture. The main observation is that the zeros of the partition function in the complex $\beta$ plane (Fisher zeros) appear to lie on the boundary of the complex basin of attraction of infrared fixed points.

{\it Fisher zeros for 4D $SU(2)$ and $U(1)$ gauge theory}. 
For 4D $SU(2)$ with Wilson action, the zeros appear to
 stabilize at a distance greater than $0.15$ from the real axis in the
 complex $\beta=4/g^2$ plane as the volume grows. That is consistent with a
 single confining basin, which is what Tomboulis's picture suggests.
 The contrast between $U(1)$ and $SU(2)$ can be seen clearly in Bazavov et
al.~\cite{Bazavov2009}, where we study the curves $\mathrm{Re}\,f''(s)=0$, $f(s)$ being an entropy density  in the
complex energy density $s$ plane. These curves define narrow tongues inside which zeros can
appear. For $U(1)$, some tongues pinch the real axis, while this is not the case
for $SU(2)$; see Fig.~1 of that reference. The $U(1)$ density of states and zeros
are studied in detail in Ref.~\cite{Bazavov2012}.

{\it Connection between Fisher's zeros and the gap}. The above results suggest that for gapped systems the 
Fisher zeros do not pinch the real axis as the volume increases. This statement can be made more precise using the transfer matrix formalism
where the partition function reads
\begin{equation}
Z(\beta)=\sum_j \lambda_j^{N_\tau},
\end{equation}
where $\lambda_j$ are the $\beta$ dependent eigenvalues of $\T$. 
This equation makes clear that for large enough $N_\tau$, the existence of a zero requires 
cancellations between at least two terms $\lambda _j ^{N_\tau}$ with similar moduli. This can be accomplished 
generically in the complex $\beta$ plane for complex $\lambda$'s. However, if the situation persists as we approach the real axis, 
this would imply degenerate real eigenvalues, a gapless situation.

{\it 2D O(3) Fisher zeros with TRG}.  
The zeros of the partition function in the complex $\beta$ plane for the 2D O(2) model have been calculated using TRG methods \cite{Denbleyker2014}. 
The method can be extended to O(3) and calculations for sizes up to $L=64$ are in progress \cite{SA}.
 The position of the zeros can be approximately predicted from 
 \begin{equation}
\frac{ \xi}{L}\simeq z_0,
\end{equation}
 for some fixed complex number $z_0$. Using the one-loop $\xi\propto e^{2\pi\beta}$, we 
 expect that the real part of the zeros should approximately grow by $\ln2/2\pi\simeq0.110$ per doubling of
$L$, plus small $\ln\beta$ corrections. For the imaginary part, we expect it to converge to a nonzero constant so the
zeros do not pinch the real axis. 
This contrasts with the O(2) model, where the lowest zero approaches the real axis as $L$
grows~\cite{Denbleyker2014}, as expected for the Kosterlitz--Thouless transition.

{\it Conclusions}. 
In summary, we  have shown that the TRG provides a conceptual framework that can be used to attempt to prove (or disprove) rigorously
the existence of an energy gap in the continuum limit at infinite volume for \nls and pure gauge theory. The central object is the transfer matrix which can be assembled by contracting local tensors made out of entire functions and approximated using truncations.  
Numerical TRG approximations for the 2D O(3) model and extensions to 3D gauge theories are in progress \cite{SA}. 
Recently developed methods for tensor networks \cite{Vallee:2026zze,Zache:2023dko,Schotte:2019cdg,Ardonne_2010,Hayata:2026rmv,Nakayama:2026fqz,Itou:2026izj,Yao:2026rya,Az-zahra:2026tpn,spectral,Akiyama:2026yhn} could be useful for this purpose. In the very near future, we expect to be able to test the hypothesis that the TRG can handle the gap scaling from low values of $\beta$ up to values beyond the crossover to the asymptotic-freedom scaling. Working at larger $\beta$ requires larger volumes. This is a challenging regime where the conjunction of numerical and rigorous methods could be used to approach the continuum limit with satisfactory control.

\section*{Acknowledgments}
This research was supported in part by the Dept. of Energy
under Award Numbers DE-SC0019139, DE-SC0010113 and DE-SC0026494.
We thank M. Douglas and S. Akiyama for detailed TRG discussions. 
We thank A. Salmodia, M. Asaduzzaman, M. Hite and  R. Samajdar for entanglement-related discussions. 
We thank the attendees of the Math Physics Seminar at the U. Iowa and especially  W. Polyzou, V. Rodgers, the late W. Klink, P. Jorgensen, P. Muhly, Z. Ozzello, B. Senseman, P. Zelle and S. Quaid for support over many years. 
We thank members of the Physics Departments at Berkeley, Stanford, Syracuse, Rochester, BNL and U. Mass Boston for suggestions and encouragement during recent visits and seminars. 
We thank the organizers and participants of the long term workshop ``New Frontiers in QCD 2026" and the workshop ``Frontiers of Quantum Computing and Classical Tensor Networks for Gauge Theories" at the Yukawa Institute for Theoretical Physics for many stimulating conversations. Many thanks to my family for support while this manuscript was written.

Assistance with the analytical discussion of the strong-coupling expansion, the partition-function zeros, and with polishing the text was provided by Claude (Anthropic). 
The research directions, the choice of methods and the interpretation of the results are the author's. 
The author takes full responsibility for the content of the article. 

\begin{thebibliography}{85}%
\makeatletter
\providecommand \@ifxundefined [1]{%
 \@ifx{#1\undefined}
}%
\providecommand \@ifnum [1]{%
 \ifnum #1\expandafter \@firstoftwo
 \else \expandafter \@secondoftwo
 \fi
}%
\providecommand \@ifx [1]{%
 \ifx #1\expandafter \@firstoftwo
 \else \expandafter \@secondoftwo
 \fi
}%
\providecommand \natexlab [1]{#1}%
\providecommand \enquote  [1]{``#1''}%
\providecommand \bibnamefont  [1]{#1}%
\providecommand \bibfnamefont [1]{#1}%
\providecommand \citenamefont [1]{#1}%
\providecommand \href@noop [0]{\@secondoftwo}%
\providecommand \href [0]{\begingroup \@sanitize@url \@href}%
\providecommand \@href[1]{\@@startlink{#1}\@@href}%
\providecommand \@@href[1]{\endgroup#1\@@endlink}%
\providecommand \@sanitize@url [0]{\catcode `\\12\catcode `\$12\catcode
  `\&12\catcode `\#12\catcode `\^12\catcode `\_12\catcode `\%12\relax}%
\providecommand \@@startlink[1]{}%
\providecommand \@@endlink[0]{}%
\providecommand \url  [0]{\begingroup\@sanitize@url \@url }%
\providecommand \@url [1]{\endgroup\@href {#1}{\urlprefix }}%
\providecommand \urlprefix  [0]{URL }%
\providecommand \Eprint [0]{\href }%
\providecommand \doibase [0]{http://dx.doi.org/}%
\providecommand \selectlanguage [0]{\@gobble}%
\providecommand \bibinfo  [0]{\@secondoftwo}%
\providecommand \bibfield  [0]{\@secondoftwo}%
\providecommand \translation [1]{[#1]}%
\providecommand \BibitemOpen [0]{}%
\providecommand \bibitemStop [0]{}%
\providecommand \bibitemNoStop [0]{.\EOS\space}%
\providecommand \EOS [0]{\spacefactor3000\relax}%
\providecommand \BibitemShut  [1]{\csname bibitem#1\endcsname}%
\let\auto@bib@innerbib\@empty
\bibitem [{\citenamefont {Jaffe}\ and\ \citenamefont
  {Witten}(2006)}]{JaffeWitten:2000}%
  \BibitemOpen
  \bibfield  {author} {\bibinfo {author} {\bibfnamefont {A.}~\bibnamefont
  {Jaffe}}\ and\ \bibinfo {author} {\bibfnamefont {E.}~\bibnamefont {Witten}},\
  }in\ \href@noop {} {\emph {\bibinfo {booktitle} {The Millennium Prize
  Problems}}},\ \bibinfo {editor} {edited by\ \bibinfo {editor} {\bibfnamefont
  {J.}~\bibnamefont {Carlson}}, \bibinfo {editor} {\bibfnamefont
  {A.}~\bibnamefont {Jaffe}}, \ and\ \bibinfo {editor} {\bibfnamefont
  {A.}~\bibnamefont {Wiles}}}\ (\bibinfo  {publisher} {American Mathematical
  Society and Clay Mathematics Institute},\ \bibinfo {address} {Providence, RI
  and Cambridge, MA},\ \bibinfo {year} {2006})\ \bibinfo {note} {official
  problem description, Clay Mathematics Institute (2000)}\BibitemShut {NoStop}%
\bibitem [{\citenamefont {Deuzeman}\ \emph {et~al.}(2008)\citenamefont
  {Deuzeman}, \citenamefont {Lombardo},\ and\ \citenamefont
  {Pallante}}]{Deuzeman:2008sc}%
  \BibitemOpen
  \bibfield  {author} {\bibinfo {author} {\bibfnamefont {A.}~\bibnamefont
  {Deuzeman}}, \bibinfo {author} {\bibfnamefont {M.~P.}\ \bibnamefont
  {Lombardo}}, \ and\ \bibinfo {author} {\bibfnamefont {E.}~\bibnamefont
  {Pallante}},\ }\href {\doibase 10.1016/j.physletb.2008.10.039} {\bibfield
  {journal} {\bibinfo  {journal} {Phys. Lett. B}\ }\textbf {\bibinfo {volume}
  {670}},\ \bibinfo {pages} {41} (\bibinfo {year} {2008})},\ \Eprint
  {http://arxiv.org/abs/0804.2905} {arXiv:0804.2905 [hep-lat]} \BibitemShut
  {NoStop}%
\bibitem [{\citenamefont {Shamir}\ \emph {et~al.}(2008)\citenamefont {Shamir},
  \citenamefont {Svetitsky},\ and\ \citenamefont {DeGrand}}]{Shamir:2008pb}%
  \BibitemOpen
  \bibfield  {author} {\bibinfo {author} {\bibfnamefont {Y.}~\bibnamefont
  {Shamir}}, \bibinfo {author} {\bibfnamefont {B.}~\bibnamefont {Svetitsky}}, \
  and\ \bibinfo {author} {\bibfnamefont {T.}~\bibnamefont {DeGrand}},\ }\href
  {\doibase 10.1103/PhysRevD.78.031502} {\bibfield  {journal} {\bibinfo
  {journal} {Phys. Rev. D}\ }\textbf {\bibinfo {volume} {78}},\ \bibinfo
  {pages} {031502} (\bibinfo {year} {2008})},\ \Eprint
  {http://arxiv.org/abs/0803.1707} {arXiv:0803.1707 [hep-lat]} \BibitemShut
  {NoStop}%
\bibitem [{\citenamefont {Jin}\ and\ \citenamefont
  {Mawhinney}(2009)}]{Jin:2009mc}%
  \BibitemOpen
  \bibfield  {author} {\bibinfo {author} {\bibfnamefont {X.-Y.}\ \bibnamefont
  {Jin}}\ and\ \bibinfo {author} {\bibfnamefont {R.~D.}\ \bibnamefont
  {Mawhinney}},\ }\href {\doibase 10.22323/1.091.0049} {\bibfield  {journal}
  {\bibinfo  {journal} {PoS}\ }\textbf {\bibinfo {volume} {LAT2009}},\ \bibinfo
  {pages} {049} (\bibinfo {year} {2009})},\ \Eprint
  {http://arxiv.org/abs/0910.3216} {arXiv:0910.3216 [hep-lat]} \BibitemShut
  {NoStop}%
\bibitem [{\citenamefont {Hasenfratz}(2010)}]{Hasenfratz:2010fi}%
  \BibitemOpen
  \bibfield  {author} {\bibinfo {author} {\bibfnamefont {A.}~\bibnamefont
  {Hasenfratz}},\ }\href {\doibase 10.1103/PhysRevD.82.014506} {\bibfield
  {journal} {\bibinfo  {journal} {Phys. Rev. D}\ }\textbf {\bibinfo {volume}
  {82}},\ \bibinfo {pages} {014506} (\bibinfo {year} {2010})},\ \Eprint
  {http://arxiv.org/abs/1004.1004} {arXiv:1004.1004 [hep-lat]} \BibitemShut
  {NoStop}%
\bibitem [{\citenamefont {Jin}\ and\ \citenamefont
  {Mawhinney}(2011)}]{Jin:2011eon}%
  \BibitemOpen
  \bibfield  {author} {\bibinfo {author} {\bibfnamefont {X.-Y.}\ \bibnamefont
  {Jin}}\ and\ \bibinfo {author} {\bibfnamefont {R.~D.}\ \bibnamefont
  {Mawhinney}},\ }\href {\doibase 10.22323/1.139.0066} {\bibfield  {journal}
  {\bibinfo  {journal} {PoS}\ }\textbf {\bibinfo {volume} {LATTICE2011}},\
  \bibinfo {pages} {066} (\bibinfo {year} {2011})},\ \Eprint
  {http://arxiv.org/abs/1203.5855} {arXiv:1203.5855 [hep-lat]} \BibitemShut
  {NoStop}%
\bibitem [{\citenamefont {Fodor}\ \emph {et~al.}(2011)\citenamefont {Fodor},
  \citenamefont {Holland}, \citenamefont {Kuti}, \citenamefont {Nogradi},\ and\
  \citenamefont {Schroeder}}]{Fodor:2011tu}%
  \BibitemOpen
  \bibfield  {author} {\bibinfo {author} {\bibfnamefont {Z.}~\bibnamefont
  {Fodor}}, \bibinfo {author} {\bibfnamefont {K.}~\bibnamefont {Holland}},
  \bibinfo {author} {\bibfnamefont {J.}~\bibnamefont {Kuti}}, \bibinfo {author}
  {\bibfnamefont {D.}~\bibnamefont {Nogradi}}, \ and\ \bibinfo {author}
  {\bibfnamefont {C.}~\bibnamefont {Schroeder}},\ }\href {\doibase
  10.1016/j.physletb.2011.07.037} {\bibfield  {journal} {\bibinfo  {journal}
  {Phys. Lett. B}\ }\textbf {\bibinfo {volume} {703}},\ \bibinfo {pages} {348}
  (\bibinfo {year} {2011})},\ \Eprint {http://arxiv.org/abs/1104.3124}
  {arXiv:1104.3124 [hep-lat]} \BibitemShut {NoStop}%
\bibitem [{\citenamefont {Appelquist}\ \emph {et~al.}(2011)\citenamefont
  {Appelquist}, \citenamefont {Fleming}, \citenamefont {Lin}, \citenamefont
  {Neil},\ and\ \citenamefont {Schaich}}]{Appelquist:2011dp}%
  \BibitemOpen
  \bibfield  {author} {\bibinfo {author} {\bibfnamefont {T.}~\bibnamefont
  {Appelquist}}, \bibinfo {author} {\bibfnamefont {G.~T.}\ \bibnamefont
  {Fleming}}, \bibinfo {author} {\bibfnamefont {M.~F.}\ \bibnamefont {Lin}},
  \bibinfo {author} {\bibfnamefont {E.~T.}\ \bibnamefont {Neil}}, \ and\
  \bibinfo {author} {\bibfnamefont {D.~A.}\ \bibnamefont {Schaich}},\ }\href
  {\doibase 10.1103/PhysRevD.84.054501} {\bibfield  {journal} {\bibinfo
  {journal} {Phys. Rev. D}\ }\textbf {\bibinfo {volume} {84}},\ \bibinfo
  {pages} {054501} (\bibinfo {year} {2011})},\ \Eprint
  {http://arxiv.org/abs/1106.2148} {arXiv:1106.2148 [hep-lat]} \BibitemShut
  {NoStop}%
\bibitem [{\citenamefont {Deuzeman}\ \emph {et~al.}(2011)\citenamefont
  {Deuzeman}, \citenamefont {Lombardo}, \citenamefont {Nunes~da Silva},\ and\
  \citenamefont {Pallante}}]{Deuzeman:2011pa}%
  \BibitemOpen
  \bibfield  {author} {\bibinfo {author} {\bibfnamefont {A.}~\bibnamefont
  {Deuzeman}}, \bibinfo {author} {\bibfnamefont {M.~P.}\ \bibnamefont
  {Lombardo}}, \bibinfo {author} {\bibfnamefont {T.}~\bibnamefont {Nunes~da
  Silva}}, \ and\ \bibinfo {author} {\bibfnamefont {E.}~\bibnamefont
  {Pallante}},\ }\href {\doibase 10.22323/1.139.0321} {\bibfield  {journal}
  {\bibinfo  {journal} {PoS}\ }\textbf {\bibinfo {volume} {LATTICE2011}},\
  \bibinfo {pages} {321} (\bibinfo {year} {2011})},\ \Eprint
  {http://arxiv.org/abs/1111.2590} {arXiv:1111.2590 [hep-lat]} \BibitemShut
  {NoStop}%
\bibitem [{\citenamefont {Aoki}\ \emph {et~al.}(2012)\citenamefont {Aoki},
  \citenamefont {Aoyama}, \citenamefont {Kurachi}, \citenamefont {Maskawa},
  \citenamefont {Nagai}, \citenamefont {Ohki}, \citenamefont {Shibata},
  \citenamefont {Yamawaki},\ and\ \citenamefont {Yamazaki}}]{Aoki:2012eq}%
  \BibitemOpen
  \bibfield  {author} {\bibinfo {author} {\bibfnamefont {Y.}~\bibnamefont
  {Aoki}}, \bibinfo {author} {\bibfnamefont {T.}~\bibnamefont {Aoyama}},
  \bibinfo {author} {\bibfnamefont {M.}~\bibnamefont {Kurachi}}, \bibinfo
  {author} {\bibfnamefont {T.}~\bibnamefont {Maskawa}}, \bibinfo {author}
  {\bibfnamefont {K.-i.}\ \bibnamefont {Nagai}}, \bibinfo {author}
  {\bibfnamefont {H.}~\bibnamefont {Ohki}}, \bibinfo {author} {\bibfnamefont
  {A.}~\bibnamefont {Shibata}}, \bibinfo {author} {\bibfnamefont
  {K.}~\bibnamefont {Yamawaki}}, \ and\ \bibinfo {author} {\bibfnamefont
  {T.}~\bibnamefont {Yamazaki}},\ }\href {\doibase 10.1103/PhysRevD.86.054506}
  {\bibfield  {journal} {\bibinfo  {journal} {Phys. Rev. D}\ }\textbf {\bibinfo
  {volume} {86}},\ \bibinfo {pages} {054506} (\bibinfo {year} {2012})},\
  \Eprint {http://arxiv.org/abs/1207.3060} {arXiv:1207.3060 [hep-lat]}
  \BibitemShut {NoStop}%
\bibitem [{\citenamefont {Kuti}(2014)}]{Kuti:2014epa}%
  \BibitemOpen
  \bibfield  {author} {\bibinfo {author} {\bibfnamefont {J.}~\bibnamefont
  {Kuti}},\ }\href {\doibase 10.22323/1.187.0004} {\bibfield  {journal}
  {\bibinfo  {journal} {PoS}\ }\textbf {\bibinfo {volume} {LATTICE2013}},\
  \bibinfo {pages} {004} (\bibinfo {year} {2014})}\BibitemShut {NoStop}%
\bibitem [{\citenamefont {DeGrand}(2016)}]{DeGrand:2015zxa}%
  \BibitemOpen
  \bibfield  {author} {\bibinfo {author} {\bibfnamefont {T.}~\bibnamefont
  {DeGrand}},\ }\href {\doibase 10.1103/RevModPhys.88.015001} {\bibfield
  {journal} {\bibinfo  {journal} {Rev. Mod. Phys.}\ }\textbf {\bibinfo {volume}
  {88}},\ \bibinfo {pages} {015001} (\bibinfo {year} {2016})},\ \Eprint
  {http://arxiv.org/abs/1510.05018} {arXiv:1510.05018 [hep-ph]} \BibitemShut
  {NoStop}%
\bibitem [{\citenamefont {Hasenfratz}\ and\ \citenamefont
  {Peterson}(2024)}]{Hasenfratz:2024fad}%
  \BibitemOpen
  \bibfield  {author} {\bibinfo {author} {\bibfnamefont {A.}~\bibnamefont
  {Hasenfratz}}\ and\ \bibinfo {author} {\bibfnamefont {C.~T.}\ \bibnamefont
  {Peterson}},\ }\href {\doibase 10.1103/PhysRevD.109.114507} {\bibfield
  {journal} {\bibinfo  {journal} {Phys. Rev. D}\ }\textbf {\bibinfo {volume}
  {109}},\ \bibinfo {pages} {114507} (\bibinfo {year} {2024})},\ \Eprint
  {http://arxiv.org/abs/2402.18038} {arXiv:2402.18038 [hep-lat]} \BibitemShut
  {NoStop}%
\bibitem [{\citenamefont {Aoki}\ \emph {et~al.}(2025)\citenamefont {Aoki},
  \citenamefont {Aoyama}, \citenamefont {Bennett}, \citenamefont {Maskawa},
  \citenamefont {Miura}, \citenamefont {Ohki}, \citenamefont {Rinaldi},
  \citenamefont {Shibata}, \citenamefont {Yamawaki},\ and\ \citenamefont
  {Yamazaki}}]{LatKMI:2025kti}%
  \BibitemOpen
  \bibfield  {author} {\bibinfo {author} {\bibfnamefont {Y.}~\bibnamefont
  {Aoki}}, \bibinfo {author} {\bibfnamefont {T.}~\bibnamefont {Aoyama}},
  \bibinfo {author} {\bibfnamefont {E.}~\bibnamefont {Bennett}}, \bibinfo
  {author} {\bibfnamefont {T.}~\bibnamefont {Maskawa}}, \bibinfo {author}
  {\bibfnamefont {K.}~\bibnamefont {Miura}}, \bibinfo {author} {\bibfnamefont
  {H.}~\bibnamefont {Ohki}}, \bibinfo {author} {\bibfnamefont {E.}~\bibnamefont
  {Rinaldi}}, \bibinfo {author} {\bibfnamefont {A.}~\bibnamefont {Shibata}},
  \bibinfo {author} {\bibfnamefont {K.}~\bibnamefont {Yamawaki}}, \ and\
  \bibinfo {author} {\bibfnamefont {T.}~\bibnamefont {Yamazaki}} (\bibinfo
  {collaboration} {LatKMI}),\ }\href {\doibase 10.1103/vnml-g6nx} {\bibfield
  {journal} {\bibinfo  {journal} {Phys. Rev. D}\ }\textbf {\bibinfo {volume}
  {112}},\ \bibinfo {pages} {114503} (\bibinfo {year} {2025})},\ \Eprint
  {http://arxiv.org/abs/2505.08658} {arXiv:2505.08658 [hep-lat]} \BibitemShut
  {NoStop}%
\bibitem [{\citenamefont {Fodor}\ \emph {et~al.}(2018)\citenamefont {Fodor},
  \citenamefont {Holland}, \citenamefont {Kuti}, \citenamefont {Nogradi},\ and\
  \citenamefont {Wong}}]{Fodor:2017gtj}%
  \BibitemOpen
  \bibfield  {author} {\bibinfo {author} {\bibfnamefont {Z.}~\bibnamefont
  {Fodor}}, \bibinfo {author} {\bibfnamefont {K.}~\bibnamefont {Holland}},
  \bibinfo {author} {\bibfnamefont {J.}~\bibnamefont {Kuti}}, \bibinfo {author}
  {\bibfnamefont {D.}~\bibnamefont {Nogradi}}, \ and\ \bibinfo {author}
  {\bibfnamefont {C.~H.}\ \bibnamefont {Wong}},\ }\href {\doibase
  10.1016/j.physletb.2018.02.008} {\bibfield  {journal} {\bibinfo  {journal}
  {Phys. Lett. B}\ }\textbf {\bibinfo {volume} {779}},\ \bibinfo {pages} {230}
  (\bibinfo {year} {2018})},\ \Eprint {http://arxiv.org/abs/1710.09262}
  {arXiv:1710.09262 [hep-lat]} \BibitemShut {NoStop}%
\bibitem [{\citenamefont {Klinger}\ \emph {et~al.}(2026)\citenamefont
  {Klinger}, \citenamefont {Kaiser}, \citenamefont {Philipsen},\ and\
  \citenamefont {Schaible}}]{klinger2026phasestructuremasslessmanyflavour}%
  \BibitemOpen
  \bibfield  {author} {\bibinfo {author} {\bibfnamefont {J.~P.}\ \bibnamefont
  {Klinger}}, \bibinfo {author} {\bibfnamefont {R.}~\bibnamefont {Kaiser}},
  \bibinfo {author} {\bibfnamefont {O.}~\bibnamefont {Philipsen}}, \ and\
  \bibinfo {author} {\bibfnamefont {J.}~\bibnamefont {Schaible}},\ }\href
  {https://arxiv.org/abs/2603.20099} {\enquote {\bibinfo {title} {On the phase
  structure of massless many-flavour {QCD} with staggered fermions},}\ }
  (\bibinfo {year} {2026}),\ \Eprint {http://arxiv.org/abs/2603.20099}
  {arXiv:2603.20099 [hep-lat]} \BibitemShut {NoStop}%
\bibitem [{\citenamefont {Saleh}\ \emph {et~al.}(2026)\citenamefont {Saleh},
  \citenamefont {Hite}, \citenamefont {Floor},\ and\ \citenamefont
  {Meurice}}]{Saleh:2026qxh}%
  \BibitemOpen
  \bibfield  {author} {\bibinfo {author} {\bibfnamefont {A.}~\bibnamefont
  {Saleh}}, \bibinfo {author} {\bibfnamefont {M.}~\bibnamefont {Hite}},
  \bibinfo {author} {\bibfnamefont {D.}~\bibnamefont {Floor}}, \ and\ \bibinfo
  {author} {\bibfnamefont {Y.}~\bibnamefont {Meurice}},\ }\href@noop {} {\
  (\bibinfo {year} {2026})},\ \Eprint {http://arxiv.org/abs/2606.14642}
  {arXiv:2606.14642 [hep-lat]} \BibitemShut {NoStop}%
\bibitem [{\citenamefont
  {{OpenAI}}(2026{\natexlab{a}})}]{OpenAI:2026YMSubmission}%
  \BibitemOpen
  \bibfield  {author} {\bibinfo {author} {\bibnamefont {{OpenAI}}},\ }\href
  {https://github.com/yang-mills-group/OpenAI-YM-20261028} {\enquote {\bibinfo
  {title} {{Yang--Mills} construction: {Lean} submission of 28 {October}
  2026},}\ }\bibinfo {howpublished} {GitHub repository
  \texttt{yang-mills-group/OpenAI-YM-20261028}} (\bibinfo {year}
  {2026}{\natexlab{a}})\BibitemShut {NoStop}%
\bibitem [{\citenamefont {{Yang--Mills
  group}}(2026)}]{YMGroup:2026Assessment1}%
  \BibitemOpen
  \bibfield  {author} {\bibinfo {author} {\bibnamefont {{Yang--Mills group}}},\
  }\href
  {https://github.com/yang-mills-group/YM/blob/main/docs/assessment-1.pdf}
  {\emph {\bibinfo {title} {Validation of the {OpenAI} {Yang--Mills}
  construction: Summary of results and independent validation}}},\ \bibinfo
  {type} {Tech. Rep.}\ (\bibinfo  {institution} {Yang--Mills group},\ \bibinfo
  {year} {2026})\ \bibinfo {note} {assessment 1, Nov.~10, 2026 release;
  prepared by M.~R.~Douglas, A.~Jaffe, R.~Nissim and F.~Rajasekaran. Based on
  Lean code submitted by {OpenAI} on {October} 28, 2026}\BibitemShut {NoStop}%
\bibitem [{\citenamefont {Ba{\l}aban}(1987)}]{Balaban:1987}%
  \BibitemOpen
  \bibfield  {author} {\bibinfo {author} {\bibfnamefont {T.}~\bibnamefont
  {Ba{\l}aban}},\ }\href@noop {} {\bibfield  {journal} {\bibinfo  {journal}
  {Commun. Math. Phys.}\ }\textbf {\bibinfo {volume} {109}},\ \bibinfo {pages}
  {249} (\bibinfo {year} {1987})}\BibitemShut {NoStop}%
\bibitem [{\citenamefont {Ba{\l}aban}(1989)}]{Balaban:1989}%
  \BibitemOpen
  \bibfield  {author} {\bibinfo {author} {\bibfnamefont {T.}~\bibnamefont
  {Ba{\l}aban}},\ }\href@noop {} {\bibfield  {journal} {\bibinfo  {journal}
  {Commun. Math. Phys.}\ }\textbf {\bibinfo {volume} {122}},\ \bibinfo {pages}
  {175} (\bibinfo {year} {1989})}\BibitemShut {NoStop}%
\bibitem [{\citenamefont {Douglas}(2026)}]{Douglas:2026ssj}%
  \BibitemOpen
  \bibfield  {author} {\bibinfo {author} {\bibfnamefont {M.~R.}\ \bibnamefont
  {Douglas}},\ }\href {\doibase 10.1038/s42254-025-00909-2} {\bibfield
  {journal} {\bibinfo  {journal} {Nature Rev. Phys.}\ }\textbf {\bibinfo
  {volume} {8}},\ \bibinfo {pages} {86} (\bibinfo {year} {2026})}\BibitemShut
  {NoStop}%
\bibitem [{\citenamefont {Levin}\ and\ \citenamefont
  {Nave}(2007)}]{LevinNave:2007}%
  \BibitemOpen
  \bibfield  {author} {\bibinfo {author} {\bibfnamefont {M.}~\bibnamefont
  {Levin}}\ and\ \bibinfo {author} {\bibfnamefont {C.~P.}\ \bibnamefont
  {Nave}},\ }\href@noop {} {\bibfield  {journal} {\bibinfo  {journal} {Phys.
  Rev. Lett.}\ }\textbf {\bibinfo {volume} {99}},\ \bibinfo {pages} {120601}
  (\bibinfo {year} {2007})},\ \Eprint {http://arxiv.org/abs/cond-mat/0611687}
  {arXiv:cond-mat/0611687} \BibitemShut {NoStop}%
\bibitem [{\citenamefont {Xie}\ \emph {et~al.}(2009)\citenamefont {Xie},
  \citenamefont {Jiang}, \citenamefont {Chen}, \citenamefont {Weng},\ and\
  \citenamefont {Xiang}}]{Xie:2009zzd}%
  \BibitemOpen
  \bibfield  {author} {\bibinfo {author} {\bibfnamefont {Z.~Y.}\ \bibnamefont
  {Xie}}, \bibinfo {author} {\bibfnamefont {H.~C.}\ \bibnamefont {Jiang}},
  \bibinfo {author} {\bibfnamefont {Q.~N.}\ \bibnamefont {Chen}}, \bibinfo
  {author} {\bibfnamefont {Z.~Y.}\ \bibnamefont {Weng}}, \ and\ \bibinfo
  {author} {\bibfnamefont {T.}~\bibnamefont {Xiang}},\ }\href {\doibase
  10.1103/PhysRevLett.103.160601} {\bibfield  {journal} {\bibinfo  {journal}
  {Phys. Rev. Lett.}\ }\textbf {\bibinfo {volume} {103}},\ \bibinfo {pages}
  {160601} (\bibinfo {year} {2009})},\ \Eprint {http://arxiv.org/abs/0809.0182}
  {arXiv:0809.0182 [cond-mat.str-el]} \BibitemShut {NoStop}%
\bibitem [{\citenamefont {Xie}\ \emph {et~al.}(2012)\citenamefont {Xie},
  \citenamefont {Chen}, \citenamefont {Qin}, \citenamefont {Zhu}, \citenamefont
  {Yang},\ and\ \citenamefont {Xiang}}]{Xie:2012HOTRG}%
  \BibitemOpen
  \bibfield  {author} {\bibinfo {author} {\bibfnamefont {Z.~Y.}\ \bibnamefont
  {Xie}}, \bibinfo {author} {\bibfnamefont {J.}~\bibnamefont {Chen}}, \bibinfo
  {author} {\bibfnamefont {M.~P.}\ \bibnamefont {Qin}}, \bibinfo {author}
  {\bibfnamefont {J.~W.}\ \bibnamefont {Zhu}}, \bibinfo {author} {\bibfnamefont
  {L.~P.}\ \bibnamefont {Yang}}, \ and\ \bibinfo {author} {\bibfnamefont
  {T.}~\bibnamefont {Xiang}},\ }\href@noop {} {\bibfield  {journal} {\bibinfo
  {journal} {Phys. Rev. B}\ }\textbf {\bibinfo {volume} {86}},\ \bibinfo
  {pages} {045139} (\bibinfo {year} {2012})},\ \Eprint
  {http://arxiv.org/abs/1201.1144} {arXiv:1201.1144} \BibitemShut {NoStop}%
\bibitem [{\citenamefont {Evenbly}\ and\ \citenamefont
  {Vidal}(2015)}]{EvenblyVidal:2015}%
  \BibitemOpen
  \bibfield  {author} {\bibinfo {author} {\bibfnamefont {G.}~\bibnamefont
  {Evenbly}}\ and\ \bibinfo {author} {\bibfnamefont {G.}~\bibnamefont
  {Vidal}},\ }\href@noop {} {\bibfield  {journal} {\bibinfo  {journal} {Phys.
  Rev. Lett.}\ }\textbf {\bibinfo {volume} {115}},\ \bibinfo {pages} {180405}
  (\bibinfo {year} {2015})},\ \Eprint {http://arxiv.org/abs/1412.0732}
  {arXiv:1412.0732} \BibitemShut {NoStop}%
\bibitem [{\citenamefont {Yang}\ \emph {et~al.}(2017)\citenamefont {Yang},
  \citenamefont {Gu},\ and\ \citenamefont {Wen}}]{YangGuWen:2017}%
  \BibitemOpen
  \bibfield  {author} {\bibinfo {author} {\bibfnamefont {S.}~\bibnamefont
  {Yang}}, \bibinfo {author} {\bibfnamefont {Z.-C.}\ \bibnamefont {Gu}}, \ and\
  \bibinfo {author} {\bibfnamefont {X.-G.}\ \bibnamefont {Wen}},\ }\href@noop
  {} {\bibfield  {journal} {\bibinfo  {journal} {Phys. Rev. Lett.}\ }\textbf
  {\bibinfo {volume} {118}},\ \bibinfo {pages} {110504} (\bibinfo {year}
  {2017})},\ \Eprint {http://arxiv.org/abs/1512.04938} {arXiv:1512.04938}
  \BibitemShut {NoStop}%
\bibitem [{\citenamefont {Liu}\ \emph {et~al.}(2013)\citenamefont {Liu},
  \citenamefont {Meurice}, \citenamefont {Qin}, \citenamefont {Unmuth-Yockey},
  \citenamefont {Xiang}, \citenamefont {Xie}, \citenamefont {Yu},\ and\
  \citenamefont {Zou}}]{Liu:2013PRD}%
  \BibitemOpen
  \bibfield  {author} {\bibinfo {author} {\bibfnamefont {Y.}~\bibnamefont
  {Liu}}, \bibinfo {author} {\bibfnamefont {Y.}~\bibnamefont {Meurice}},
  \bibinfo {author} {\bibfnamefont {M.~P.}\ \bibnamefont {Qin}}, \bibinfo
  {author} {\bibfnamefont {J.}~\bibnamefont {Unmuth-Yockey}}, \bibinfo {author}
  {\bibfnamefont {T.}~\bibnamefont {Xiang}}, \bibinfo {author} {\bibfnamefont
  {Z.~Y.}\ \bibnamefont {Xie}}, \bibinfo {author} {\bibfnamefont {J.~F.}\
  \bibnamefont {Yu}}, \ and\ \bibinfo {author} {\bibfnamefont {H.}~\bibnamefont
  {Zou}},\ }\href {\doibase 10.1103/PhysRevD.88.056005} {\bibfield  {journal}
  {\bibinfo  {journal} {Phys. Rev. D}\ }\textbf {\bibinfo {volume} {88}},\
  \bibinfo {pages} {056005} (\bibinfo {year} {2013})},\ \Eprint
  {http://arxiv.org/abs/1307.6543} {arXiv:1307.6543} \BibitemShut {NoStop}%
\bibitem [{\citenamefont {Shimizu}\ and\ \citenamefont
  {Kuramashi}(2018)}]{Shimizu:2017onf}%
  \BibitemOpen
  \bibfield  {author} {\bibinfo {author} {\bibfnamefont {Y.}~\bibnamefont
  {Shimizu}}\ and\ \bibinfo {author} {\bibfnamefont {Y.}~\bibnamefont
  {Kuramashi}},\ }\href {\doibase 10.1103/PhysRevD.97.034502} {\bibfield
  {journal} {\bibinfo  {journal} {Phys. Rev. D}\ }\textbf {\bibinfo {volume}
  {97}},\ \bibinfo {pages} {034502} (\bibinfo {year} {2018})},\ \Eprint
  {http://arxiv.org/abs/1712.07808} {arXiv:1712.07808 [hep-lat]} \BibitemShut
  {NoStop}%
\bibitem [{\citenamefont {Kadoh}\ \emph {et~al.}(2019)\citenamefont {Kadoh},
  \citenamefont {Kuramashi}, \citenamefont {Nakamura}, \citenamefont {Sakai},
  \citenamefont {Takeda},\ and\ \citenamefont {Yoshimura}}]{Kadoh:2018tis}%
  \BibitemOpen
  \bibfield  {author} {\bibinfo {author} {\bibfnamefont {D.}~\bibnamefont
  {Kadoh}}, \bibinfo {author} {\bibfnamefont {Y.}~\bibnamefont {Kuramashi}},
  \bibinfo {author} {\bibfnamefont {Y.}~\bibnamefont {Nakamura}}, \bibinfo
  {author} {\bibfnamefont {R.}~\bibnamefont {Sakai}}, \bibinfo {author}
  {\bibfnamefont {S.}~\bibnamefont {Takeda}}, \ and\ \bibinfo {author}
  {\bibfnamefont {Y.}~\bibnamefont {Yoshimura}},\ }\href {\doibase
  10.1007/JHEP05(2019)184} {\bibfield  {journal} {\bibinfo  {journal} {JHEP}\
  }\textbf {\bibinfo {volume} {05}},\ \bibinfo {pages} {184} (\bibinfo {year}
  {2019})},\ \Eprint {http://arxiv.org/abs/1811.12376} {arXiv:1811.12376
  [hep-lat]} \BibitemShut {NoStop}%
\bibitem [{\citenamefont {Sakai}\ \emph {et~al.}(2017)\citenamefont {Sakai},
  \citenamefont {Takeda},\ and\ \citenamefont {Yoshimura}}]{Sakai:2017jwp}%
  \BibitemOpen
  \bibfield  {author} {\bibinfo {author} {\bibfnamefont {R.}~\bibnamefont
  {Sakai}}, \bibinfo {author} {\bibfnamefont {S.}~\bibnamefont {Takeda}}, \
  and\ \bibinfo {author} {\bibfnamefont {Y.}~\bibnamefont {Yoshimura}},\ }\href
  {\doibase 10.1093/ptep/ptx080} {\bibfield  {journal} {\bibinfo  {journal}
  {PTEP}\ }\textbf {\bibinfo {volume} {2017}},\ \bibinfo {pages} {063B07}
  (\bibinfo {year} {2017})},\ \Eprint {http://arxiv.org/abs/1705.07764}
  {arXiv:1705.07764 [hep-lat]} \BibitemShut {NoStop}%
\bibitem [{\citenamefont {Asaduzzaman}\ \emph {et~al.}(2020)\citenamefont
  {Asaduzzaman}, \citenamefont {Catterall},\ and\ \citenamefont
  {Unmuth-Yockey}}]{Asaduzzaman:2019mtx}%
  \BibitemOpen
  \bibfield  {author} {\bibinfo {author} {\bibfnamefont {M.}~\bibnamefont
  {Asaduzzaman}}, \bibinfo {author} {\bibfnamefont {S.}~\bibnamefont
  {Catterall}}, \ and\ \bibinfo {author} {\bibfnamefont {J.}~\bibnamefont
  {Unmuth-Yockey}},\ }\href {\doibase 10.1103/PhysRevD.102.054510} {\bibfield
  {journal} {\bibinfo  {journal} {Phys. Rev. D}\ }\textbf {\bibinfo {volume}
  {102}},\ \bibinfo {pages} {054510} (\bibinfo {year} {2020})},\ \Eprint
  {http://arxiv.org/abs/1905.13061} {arXiv:1905.13061 [hep-lat]} \BibitemShut
  {NoStop}%
\bibitem [{\citenamefont {Bloch}\ \emph {et~al.}(2021)\citenamefont {Bloch},
  \citenamefont {Jha}, \citenamefont {Lohmayer},\ and\ \citenamefont
  {Meister}}]{Bloch:2021mjw}%
  \BibitemOpen
  \bibfield  {author} {\bibinfo {author} {\bibfnamefont {J.}~\bibnamefont
  {Bloch}}, \bibinfo {author} {\bibfnamefont {R.~G.}\ \bibnamefont {Jha}},
  \bibinfo {author} {\bibfnamefont {R.}~\bibnamefont {Lohmayer}}, \ and\
  \bibinfo {author} {\bibfnamefont {M.}~\bibnamefont {Meister}},\ }\href
  {\doibase 10.1103/PhysRevD.104.094517} {\bibfield  {journal} {\bibinfo
  {journal} {Phys. Rev. D}\ }\textbf {\bibinfo {volume} {104}},\ \bibinfo
  {pages} {094517} (\bibinfo {year} {2021})},\ \Eprint
  {http://arxiv.org/abs/2105.08066} {arXiv:2105.08066 [hep-lat]} \BibitemShut
  {NoStop}%
\bibitem [{\citenamefont {Butt}\ \emph {et~al.}(2020)\citenamefont {Butt},
  \citenamefont {Catterall}, \citenamefont {Meurice}, \citenamefont {Sakai},\
  and\ \citenamefont {Unmuth-Yockey}}]{Butt:2019uul}%
  \BibitemOpen
  \bibfield  {author} {\bibinfo {author} {\bibfnamefont {N.}~\bibnamefont
  {Butt}}, \bibinfo {author} {\bibfnamefont {S.}~\bibnamefont {Catterall}},
  \bibinfo {author} {\bibfnamefont {Y.}~\bibnamefont {Meurice}}, \bibinfo
  {author} {\bibfnamefont {R.}~\bibnamefont {Sakai}}, \ and\ \bibinfo {author}
  {\bibfnamefont {J.}~\bibnamefont {Unmuth-Yockey}},\ }\href {\doibase
  10.1103/PhysRevD.101.094509} {\bibfield  {journal} {\bibinfo  {journal}
  {Phys. Rev. D}\ }\textbf {\bibinfo {volume} {101}},\ \bibinfo {pages}
  {094509} (\bibinfo {year} {2020})},\ \Eprint
  {http://arxiv.org/abs/1911.01285} {arXiv:1911.01285 [hep-lat]} \BibitemShut
  {NoStop}%
\bibitem [{\citenamefont {Meurice}\ \emph {et~al.}(2022)\citenamefont
  {Meurice}, \citenamefont {Sakai},\ and\ \citenamefont
  {Unmuth-Yockey}}]{Meurice:2022RMP}%
  \BibitemOpen
  \bibfield  {author} {\bibinfo {author} {\bibfnamefont {Y.}~\bibnamefont
  {Meurice}}, \bibinfo {author} {\bibfnamefont {R.}~\bibnamefont {Sakai}}, \
  and\ \bibinfo {author} {\bibfnamefont {J.}~\bibnamefont {Unmuth-Yockey}},\
  }\href {\doibase 10.1103/RevModPhys.94.025005} {\bibfield  {journal}
  {\bibinfo  {journal} {Rev. Mod. Phys.}\ }\textbf {\bibinfo {volume} {94}},\
  \bibinfo {pages} {025005} (\bibinfo {year} {2022})},\ \Eprint
  {http://arxiv.org/abs/2010.06539} {arXiv:2010.06539} \BibitemShut {NoStop}%
\bibitem [{\citenamefont {Akiyama}\ \emph
  {et~al.}(2024{\natexlab{a}})\citenamefont {Akiyama}, \citenamefont
  {Meurice},\ and\ \citenamefont {Sakai}}]{Akiyama:2024ush}%
  \BibitemOpen
  \bibfield  {author} {\bibinfo {author} {\bibfnamefont {S.}~\bibnamefont
  {Akiyama}}, \bibinfo {author} {\bibfnamefont {Y.}~\bibnamefont {Meurice}}, \
  and\ \bibinfo {author} {\bibfnamefont {R.}~\bibnamefont {Sakai}},\ }\href
  {\doibase 10.1088/1361-648X/ad4760} {\bibfield  {journal} {\bibinfo
  {journal} {J. Phys. Condens. Matter}\ }\textbf {\bibinfo {volume} {36}},\
  \bibinfo {pages} {343002} (\bibinfo {year} {2024}{\natexlab{a}})},\ \Eprint
  {http://arxiv.org/abs/2401.08542} {arXiv:2401.08542 [hep-lat]} \BibitemShut
  {NoStop}%
\bibitem [{\citenamefont {Akiyama}\ \emph
  {et~al.}(2024{\natexlab{b}})\citenamefont {Akiyama}, \citenamefont {Jha},\
  and\ \citenamefont {Unmuth-Yockey}}]{Akiyama:2024qgv}%
  \BibitemOpen
  \bibfield  {author} {\bibinfo {author} {\bibfnamefont {S.}~\bibnamefont
  {Akiyama}}, \bibinfo {author} {\bibfnamefont {R.~G.}\ \bibnamefont {Jha}}, \
  and\ \bibinfo {author} {\bibfnamefont {J.}~\bibnamefont {Unmuth-Yockey}},\
  }\href {\doibase 10.1103/PhysRevD.110.034519} {\bibfield  {journal} {\bibinfo
   {journal} {Phys. Rev. D}\ }\textbf {\bibinfo {volume} {110}},\ \bibinfo
  {pages} {034519} (\bibinfo {year} {2024}{\natexlab{b}})},\ \Eprint
  {http://arxiv.org/abs/2406.10081} {arXiv:2406.10081 [hep-lat]} \BibitemShut
  {NoStop}%
\bibitem [{\citenamefont {Samberger}\ \emph {et~al.}(2026)\citenamefont
  {Samberger}, \citenamefont {Bloch}, \citenamefont {Lohmayer},\ and\
  \citenamefont {Wettig}}]{Samberger:2025hsr}%
  \BibitemOpen
  \bibfield  {author} {\bibinfo {author} {\bibfnamefont {T.}~\bibnamefont
  {Samberger}}, \bibinfo {author} {\bibfnamefont {J.}~\bibnamefont {Bloch}},
  \bibinfo {author} {\bibfnamefont {R.}~\bibnamefont {Lohmayer}}, \ and\
  \bibinfo {author} {\bibfnamefont {T.}~\bibnamefont {Wettig}},\ }\href
  {\doibase 10.1016/j.nuclphysb.2025.117267} {\bibfield  {journal} {\bibinfo
  {journal} {Nucl. Phys. B}\ }\textbf {\bibinfo {volume} {1024}},\ \bibinfo
  {pages} {117267} (\bibinfo {year} {2026})},\ \Eprint
  {http://arxiv.org/abs/2508.09891} {arXiv:2508.09891 [hep-lat]} \BibitemShut
  {NoStop}%
\bibitem [{\citenamefont {Tomboulis}(2007{\natexlab{a}})}]{Tomboulis:2007pos}%
  \BibitemOpen
  \bibfield  {author} {\bibinfo {author} {\bibfnamefont {E.~T.}\ \bibnamefont
  {Tomboulis}},\ }in\ \href@noop {} {\emph {\bibinfo {booktitle} {Proceedings
  of the XXV International Symposium on Lattice Field Theory (LATTICE
  2007)}}},\ \bibinfo {series} {PoS}, Vol.\ \bibinfo {volume} {LATTICE2007}\
  (\bibinfo {year} {2007})\ p.\ \bibinfo {pages} {336},\ \Eprint
  {http://arxiv.org/abs/0710.1894} {arXiv:0710.1894 [hep-lat]} \BibitemShut
  {NoStop}%
\bibitem [{\citenamefont {Naravane}\ \emph {et~al.}(2026)\citenamefont
  {Naravane}, \citenamefont {Sugimoto}, \citenamefont {Akiyama}, \citenamefont
  {Haegeman},\ and\ \citenamefont {Ueda}}]{Naravane:2026JHEP}%
  \BibitemOpen
  \bibfield  {author} {\bibinfo {author} {\bibfnamefont {A.}~\bibnamefont
  {Naravane}}, \bibinfo {author} {\bibfnamefont {Y.}~\bibnamefont {Sugimoto}},
  \bibinfo {author} {\bibfnamefont {S.}~\bibnamefont {Akiyama}}, \bibinfo
  {author} {\bibfnamefont {J.}~\bibnamefont {Haegeman}}, \ and\ \bibinfo
  {author} {\bibfnamefont {A.}~\bibnamefont {Ueda}},\ }\href {\doibase
  10.1007/JHEP07(2026)230} {\bibfield  {journal} {\bibinfo  {journal} {JHEP}\
  }\textbf {\bibinfo {volume} {07}},\ \bibinfo {pages} {230} (\bibinfo {year}
  {2026})},\ \Eprint {http://arxiv.org/abs/2602.13124} {arXiv:2602.13124}
  \BibitemShut {NoStop}%
\bibitem [{\citenamefont {Kuwahara}\ and\ \citenamefont
  {Tsuchiya}(2022)}]{KuwaharaTsuchiya:2022}%
  \BibitemOpen
  \bibfield  {author} {\bibinfo {author} {\bibfnamefont {T.}~\bibnamefont
  {Kuwahara}}\ and\ \bibinfo {author} {\bibfnamefont {A.}~\bibnamefont
  {Tsuchiya}},\ }\href@noop {} {\bibfield  {journal} {\bibinfo  {journal}
  {PTEP}\ }\textbf {\bibinfo {volume} {2022}},\ \bibinfo {pages} {093B02}
  (\bibinfo {year} {2022})},\ \Eprint {http://arxiv.org/abs/2205.08883}
  {arXiv:2205.08883} \BibitemShut {NoStop}%
\bibitem [{\citenamefont {Yosprakob}\ and\ \citenamefont
  {Okunishi}(2025)}]{YosprakobOkunishi:2025}%
  \BibitemOpen
  \bibfield  {author} {\bibinfo {author} {\bibfnamefont {A.}~\bibnamefont
  {Yosprakob}}\ and\ \bibinfo {author} {\bibfnamefont {K.}~\bibnamefont
  {Okunishi}},\ }\href@noop {} {\bibfield  {journal} {\bibinfo  {journal}
  {PTEP}\ }\textbf {\bibinfo {volume} {2025}},\ \bibinfo {pages} {033B06}
  (\bibinfo {year} {2025})},\ \Eprint {http://arxiv.org/abs/2406.16763}
  {arXiv:2406.16763} \BibitemShut {NoStop}%
\bibitem [{\citenamefont {Maeda}\ and\ \citenamefont
  {Tanizaki}(2025)}]{MaedaTanizaki:2025}%
  \BibitemOpen
  \bibfield  {author} {\bibinfo {author} {\bibfnamefont {J.}~\bibnamefont
  {Maeda}}\ and\ \bibinfo {author} {\bibfnamefont {Y.}~\bibnamefont
  {Tanizaki}},\ }\href@noop {} {\bibfield  {journal} {\bibinfo  {journal}
  {JHEP}\ }\textbf {\bibinfo {volume} {08}},\ \bibinfo {pages} {128} (\bibinfo
  {year} {2025})},\ \Eprint {http://arxiv.org/abs/2505.16546}
  {arXiv:2505.16546} \BibitemShut {NoStop}%
\bibitem [{\citenamefont {Akiyama}\ \emph {et~al.}(2026)\citenamefont
  {Akiyama}, \citenamefont {Jha}, \citenamefont {Maeda}, \citenamefont
  {Tanizaki},\ and\ \citenamefont {Unmuth-Yockey}}]{Akiyama:2026Twisted}%
  \BibitemOpen
  \bibfield  {author} {\bibinfo {author} {\bibfnamefont {S.}~\bibnamefont
  {Akiyama}}, \bibinfo {author} {\bibfnamefont {R.~G.}\ \bibnamefont {Jha}},
  \bibinfo {author} {\bibfnamefont {J.}~\bibnamefont {Maeda}}, \bibinfo
  {author} {\bibfnamefont {Y.}~\bibnamefont {Tanizaki}}, \ and\ \bibinfo
  {author} {\bibfnamefont {J.}~\bibnamefont {Unmuth-Yockey}},\ }\href@noop {}
  {\bibfield  {journal} {\bibinfo  {journal} {Phys. Rev. D}\ }\textbf {\bibinfo
  {volume} {113}},\ \bibinfo {pages} {074502} (\bibinfo {year} {2026})},\
  \Eprint {http://arxiv.org/abs/2601.02681} {arXiv:2601.02681} \BibitemShut
  {NoStop}%
\bibitem [{\citenamefont {Akiyama}(2026)}]{Akiyama:2026yhn}%
  \BibitemOpen
  \bibfield  {author} {\bibinfo {author} {\bibfnamefont {S.}~\bibnamefont
  {Akiyama}},\ }\href {\doibase 10.22323/1.518.0003} {\bibfield  {journal}
  {\bibinfo  {journal} {PoS}\ }\textbf {\bibinfo {volume} {LATTICE2025}},\
  \bibinfo {pages} {003} (\bibinfo {year} {2026})},\ \Eprint
  {http://arxiv.org/abs/2603.02741} {arXiv:2603.02741 [hep-lat]} \BibitemShut
  {NoStop}%
\bibitem [{\citenamefont {Akiyama}\ and\ \citenamefont {Meurice}(2026)}]{SA}%
  \BibitemOpen
  \bibfield  {author} {\bibinfo {author} {\bibfnamefont {S.}~\bibnamefont
  {Akiyama}}\ and\ \bibinfo {author} {\bibfnamefont {Y.}~\bibnamefont
  {Meurice}},\ }\href@noop {} {\enquote {\bibinfo {title} {Numerical scaling
  from {TRG} for spin and gauge models},}\ } (\bibinfo {year} {2026}),\
  \bibinfo {note} {work in progress}\BibitemShut {NoStop}%
\bibitem [{\citenamefont {Osterwalder}\ and\ \citenamefont
  {Schrader}(1973)}]{OS:1973}%
  \BibitemOpen
  \bibfield  {author} {\bibinfo {author} {\bibfnamefont {K.}~\bibnamefont
  {Osterwalder}}\ and\ \bibinfo {author} {\bibfnamefont {R.}~\bibnamefont
  {Schrader}},\ }\href@noop {} {\bibfield  {journal} {\bibinfo  {journal}
  {Commun. Math. Phys.}\ }\textbf {\bibinfo {volume} {31}},\ \bibinfo {pages}
  {83} (\bibinfo {year} {1973})}\BibitemShut {NoStop}%
\bibitem [{\citenamefont {Osterwalder}\ and\ \citenamefont
  {Schrader}(1975)}]{OS:1975}%
  \BibitemOpen
  \bibfield  {author} {\bibinfo {author} {\bibfnamefont {K.}~\bibnamefont
  {Osterwalder}}\ and\ \bibinfo {author} {\bibfnamefont {R.}~\bibnamefont
  {Schrader}},\ }\href@noop {} {\bibfield  {journal} {\bibinfo  {journal}
  {Commun. Math. Phys.}\ }\textbf {\bibinfo {volume} {42}},\ \bibinfo {pages}
  {281} (\bibinfo {year} {1975})},\ \bibinfo {note} {with an appendix by
  Stephen Summers}\BibitemShut {NoStop}%
\bibitem [{\citenamefont {Osterwalder}\ and\ \citenamefont
  {Seiler}(1978)}]{OsterwalderSeiler:1978}%
  \BibitemOpen
  \bibfield  {author} {\bibinfo {author} {\bibfnamefont {K.}~\bibnamefont
  {Osterwalder}}\ and\ \bibinfo {author} {\bibfnamefont {E.}~\bibnamefont
  {Seiler}},\ }\href@noop {} {\bibfield  {journal} {\bibinfo  {journal} {Ann.
  Phys.}\ }\textbf {\bibinfo {volume} {110}},\ \bibinfo {pages} {440} (\bibinfo
  {year} {1978})}\BibitemShut {NoStop}%
\bibitem [{\citenamefont {Seiler}(1982)}]{Seiler:1982}%
  \BibitemOpen
  \bibfield  {author} {\bibinfo {author} {\bibfnamefont {E.}~\bibnamefont
  {Seiler}},\ }\href@noop {} {\emph {\bibinfo {title} {Gauge Theories as a
  Problem of Constructive Quantum Field Theory and Statistical Mechanics}}},\
  \bibinfo {series} {Lecture Notes in Physics}, Vol.\ \bibinfo {volume} {159}\
  (\bibinfo  {publisher} {Springer},\ \bibinfo {address} {Berlin},\ \bibinfo
  {year} {1982})\BibitemShut {NoStop}%
\bibitem [{\citenamefont {Glimm}\ and\ \citenamefont
  {Jaffe}(1987)}]{GlimmJaffe:1987}%
  \BibitemOpen
  \bibfield  {author} {\bibinfo {author} {\bibfnamefont {J.}~\bibnamefont
  {Glimm}}\ and\ \bibinfo {author} {\bibfnamefont {A.}~\bibnamefont {Jaffe}},\
  }\href@noop {} {\emph {\bibinfo {title} {Quantum Physics: A Functional
  Integral Point of View}}},\ \bibinfo {edition} {2nd}\ ed.\ (\bibinfo
  {publisher} {Springer},\ \bibinfo {address} {New York},\ \bibinfo {year}
  {1987})\BibitemShut {NoStop}%
\bibitem [{\citenamefont {Douglas}\ \emph {et~al.}(2026)\citenamefont
  {Douglas}, \citenamefont {Hoback}, \citenamefont {Mei},\ and\ \citenamefont
  {Nissim}}]{Douglas:2026FormalQFT}%
  \BibitemOpen
  \bibfield  {author} {\bibinfo {author} {\bibfnamefont {M.~R.}\ \bibnamefont
  {Douglas}}, \bibinfo {author} {\bibfnamefont {S.}~\bibnamefont {Hoback}},
  \bibinfo {author} {\bibfnamefont {A.}~\bibnamefont {Mei}}, \ and\ \bibinfo
  {author} {\bibfnamefont {R.}~\bibnamefont {Nissim}},\ }\href@noop {}
  {\enquote {\bibinfo {title} {Formalization of {QFT}},}\ }\bibinfo
  {howpublished} {arXiv} (\bibinfo {year} {2026}),\ \Eprint
  {http://arxiv.org/abs/2603.15770} {2603.15770} \BibitemShut {NoStop}%
\bibitem [{\citenamefont {Luscher}(1977)}]{Luscher:1976ms}%
  \BibitemOpen
  \bibfield  {author} {\bibinfo {author} {\bibfnamefont {M.}~\bibnamefont
  {Luscher}},\ }\href {\doibase 10.1007/BF01614090} {\bibfield  {journal}
  {\bibinfo  {journal} {Commun. Math. Phys.}\ }\textbf {\bibinfo {volume}
  {54}},\ \bibinfo {pages} {283} (\bibinfo {year} {1977})}\BibitemShut
  {NoStop}%
\bibitem [{\citenamefont {Meurice}(2020)}]{Meurice:2020PRD}%
  \BibitemOpen
  \bibfield  {author} {\bibinfo {author} {\bibfnamefont {Y.}~\bibnamefont
  {Meurice}},\ }\href {\doibase 10.1103/PhysRevD.102.014506} {\bibfield
  {journal} {\bibinfo  {journal} {Phys. Rev. D}\ }\textbf {\bibinfo {volume}
  {102}},\ \bibinfo {pages} {014506} (\bibinfo {year} {2020})},\ \Eprint
  {http://arxiv.org/abs/2003.10986} {arXiv:2003.10986} \BibitemShut {NoStop}%
\bibitem [{\citenamefont {Smit}(2002)}]{Smit2002}%
  \BibitemOpen
  \bibfield  {author} {\bibinfo {author} {\bibfnamefont {J.}~\bibnamefont
  {Smit}},\ }\href {\doibase 10.1017/9781009402705} {\emph {\bibinfo {title}
  {Introduction to Quantum Fields on a Lattice}}},\ \bibinfo {series}
  {Cambridge Lecture Notes in Physics}, Vol.~\bibinfo {volume} {15}\ (\bibinfo
  {publisher} {Cambridge University Press},\ \bibinfo {year}
  {2002})\BibitemShut {NoStop}%
\bibitem [{\citenamefont {Bailey}\ \emph {et~al.}(2015)\citenamefont {Bailey}
  \emph {et~al.}}]{Bailey2015}%
  \BibitemOpen
  \bibfield  {author} {\bibinfo {author} {\bibfnamefont {J.~A.}\ \bibnamefont
  {Bailey}} \emph {et~al.} (\bibinfo {collaboration} {Fermilab Lattice and
  MILC}),\ }\href@noop {} {\bibfield  {journal} {\bibinfo  {journal} {Phys.
  Rev. D}\ }\textbf {\bibinfo {volume} {92}},\ \bibinfo {pages} {014024}
  (\bibinfo {year} {2015})},\ \Eprint {http://arxiv.org/abs/1503.07839}
  {arXiv:1503.07839 [hep-lat]} \BibitemShut {NoStop}%
\bibitem [{\citenamefont {Wolff}(1990)}]{Wolff1990}%
  \BibitemOpen
  \bibfield  {author} {\bibinfo {author} {\bibfnamefont {U.}~\bibnamefont
  {Wolff}},\ }\href {\doibase 10.1016/0550-3213(90)90313-3} {\bibfield
  {journal} {\bibinfo  {journal} {Nucl. Phys. B}\ }\textbf {\bibinfo {volume}
  {334}},\ \bibinfo {pages} {581} (\bibinfo {year} {1990})}\BibitemShut
  {NoStop}%
\bibitem [{\citenamefont {Caracciolo}\ \emph {et~al.}(1995)\citenamefont
  {Caracciolo}, \citenamefont {Edwards}, \citenamefont {Pelissetto},\ and\
  \citenamefont {Sokal}}]{Caracciolo1995}%
  \BibitemOpen
  \bibfield  {author} {\bibinfo {author} {\bibfnamefont {S.}~\bibnamefont
  {Caracciolo}}, \bibinfo {author} {\bibfnamefont {R.~G.}\ \bibnamefont
  {Edwards}}, \bibinfo {author} {\bibfnamefont {A.}~\bibnamefont {Pelissetto}},
  \ and\ \bibinfo {author} {\bibfnamefont {A.~D.}\ \bibnamefont {Sokal}},\
  }\href@noop {} {\bibfield  {journal} {\bibinfo  {journal} {Phys. Rev. Lett.}\
  }\textbf {\bibinfo {volume} {75}},\ \bibinfo {pages} {1891} (\bibinfo {year}
  {1995})},\ \Eprint {http://arxiv.org/abs/hep-lat/9411009}
  {arXiv:hep-lat/9411009} \BibitemShut {NoStop}%
\bibitem [{\citenamefont {{OpenAI}}(2026{\natexlab{b}})}]{OpenAI2026On}%
  \BibitemOpen
  \bibfield  {author} {\bibinfo {author} {\bibnamefont {{OpenAI}}},\ }\href
  {https://github.com/openai/math/tree/adc7f1241b42e322a6451854ab7e4b4c146bf78a/preprints/Exponential-decay-in-two-dimensional-classical-On-models-September-23-2026}
  {\enquote {\bibinfo {title} {Exponential decay in two-dimensional classical
  {$O(n)$} models},}\ }\bibinfo {howpublished} {OpenAI Math Release preprint
  (dated September 23, 2026; released October 2026), with Lean formalization}
  (\bibinfo {year} {2026}{\natexlab{b}}),\ \bibinfo {note}
  {github.com/openai/math, commit adc7f12}\BibitemShut {NoStop}%
\bibitem [{\citenamefont {Polyakov}(1975)}]{Polyakov1975}%
  \BibitemOpen
  \bibfield  {author} {\bibinfo {author} {\bibfnamefont {A.~M.}\ \bibnamefont
  {Polyakov}},\ }\href@noop {} {\bibfield  {journal} {\bibinfo  {journal}
  {Phys. Lett. B}\ }\textbf {\bibinfo {volume} {59}},\ \bibinfo {pages} {79}
  (\bibinfo {year} {1975})}\BibitemShut {NoStop}%
\bibitem [{\citenamefont {Ding}\ \emph {et~al.}(2026)\citenamefont {Ding},
  \citenamefont {Huang},\ and\ \citenamefont {Yang}}]{DingHuangYang2026}%
  \BibitemOpen
  \bibfield  {author} {\bibinfo {author} {\bibfnamefont {J.}~\bibnamefont
  {Ding}}, \bibinfo {author} {\bibfnamefont {F.}~\bibnamefont {Huang}}, \ and\
  \bibinfo {author} {\bibfnamefont {P.}~\bibnamefont {Yang}},\ }\href@noop {}
  {\bibfield  {journal} {\bibinfo  {journal} {arXiv e-prints}\ } (\bibinfo
  {year} {2026})},\ \Eprint {http://arxiv.org/abs/2611.04908}
  {arXiv:2611.04908} \BibitemShut {NoStop}%
\bibitem [{\citenamefont {Pei}(2026)}]{Pei2026}%
  \BibitemOpen
  \bibfield  {author} {\bibinfo {author} {\bibfnamefont {Y.~R.}\ \bibnamefont
  {Pei}},\ }\href@noop {} {\bibfield  {journal} {\bibinfo  {journal} {arXiv
  e-prints}\ } (\bibinfo {year} {2026})},\ \Eprint
  {http://arxiv.org/abs/2611.01532} {arXiv:2611.01532} \BibitemShut {NoStop}%
\bibitem [{\citenamefont {Unmuth-Yockey}\ \emph {et~al.}(2014)\citenamefont
  {Unmuth-Yockey}, \citenamefont {Meurice}, \citenamefont {Osborn},\ and\
  \citenamefont {Zou}}]{Unmuth-Yockey:2014afa}%
  \BibitemOpen
  \bibfield  {author} {\bibinfo {author} {\bibfnamefont {J.~F.}\ \bibnamefont
  {Unmuth-Yockey}}, \bibinfo {author} {\bibfnamefont {Y.}~\bibnamefont
  {Meurice}}, \bibinfo {author} {\bibfnamefont {J.}~\bibnamefont {Osborn}}, \
  and\ \bibinfo {author} {\bibfnamefont {H.}~\bibnamefont {Zou}},\ }\href
  {\doibase 10.22323/1.214.0325} {\bibfield  {journal} {\bibinfo  {journal}
  {PoS}\ }\textbf {\bibinfo {volume} {LATTICE2014}},\ \bibinfo {pages} {325}
  (\bibinfo {year} {2014})},\ \Eprint {http://arxiv.org/abs/1411.4213}
  {arXiv:1411.4213 [hep-lat]} \BibitemShut {NoStop}%
\bibitem [{\citenamefont {Bruckmann}\ \emph {et~al.}(2016)\citenamefont
  {Bruckmann}, \citenamefont {Gattringer}, \citenamefont {Kloiber},\ and\
  \citenamefont {Sulejmanpasic}}]{Bruckmann:2016txt}%
  \BibitemOpen
  \bibfield  {author} {\bibinfo {author} {\bibfnamefont {F.}~\bibnamefont
  {Bruckmann}}, \bibinfo {author} {\bibfnamefont {C.}~\bibnamefont
  {Gattringer}}, \bibinfo {author} {\bibfnamefont {T.}~\bibnamefont {Kloiber}},
  \ and\ \bibinfo {author} {\bibfnamefont {T.}~\bibnamefont {Sulejmanpasic}},\
  }\href {\doibase 10.1103/PhysRevD.94.114503} {\bibfield  {journal} {\bibinfo
  {journal} {Phys. Rev. D}\ }\textbf {\bibinfo {volume} {94}},\ \bibinfo
  {pages} {114503} (\bibinfo {year} {2016})},\ \Eprint
  {http://arxiv.org/abs/1607.02457} {arXiv:1607.02457 [hep-lat]} \BibitemShut
  {NoStop}%
\bibitem [{\citenamefont {Luo}\ and\ \citenamefont
  {Kuramashi}(2024)}]{Luo:2024lbh}%
  \BibitemOpen
  \bibfield  {author} {\bibinfo {author} {\bibfnamefont {X.}~\bibnamefont
  {Luo}}\ and\ \bibinfo {author} {\bibfnamefont {Y.}~\bibnamefont
  {Kuramashi}},\ }\href {\doibase 10.1007/JHEP11(2024)144} {\bibfield
  {journal} {\bibinfo  {journal} {JHEP}\ }\textbf {\bibinfo {volume} {11}},\
  \bibinfo {pages} {144} (\bibinfo {year} {2024})},\ \Eprint
  {http://arxiv.org/abs/2406.08865} {arXiv:2406.08865 [hep-lat]} \BibitemShut
  {NoStop}%
\bibitem [{\citenamefont {Hasenfratz}\ \emph {et~al.}(1990)\citenamefont
  {Hasenfratz}, \citenamefont {Maggiore},\ and\ \citenamefont
  {Niedermayer}}]{HMN1990}%
  \BibitemOpen
  \bibfield  {author} {\bibinfo {author} {\bibfnamefont {P.}~\bibnamefont
  {Hasenfratz}}, \bibinfo {author} {\bibfnamefont {M.}~\bibnamefont
  {Maggiore}}, \ and\ \bibinfo {author} {\bibfnamefont {F.}~\bibnamefont
  {Niedermayer}},\ }\href@noop {} {\bibfield  {journal} {\bibinfo  {journal}
  {Phys. Lett. B}\ }\textbf {\bibinfo {volume} {245}},\ \bibinfo {pages} {522}
  (\bibinfo {year} {1990})}\BibitemShut {NoStop}%
\bibitem [{\citenamefont {Tomboulis}(2003)}]{Tomboulis:2003short}%
  \BibitemOpen
  \bibfield  {author} {\bibinfo {author} {\bibfnamefont {E.~T.}\ \bibnamefont
  {Tomboulis}},\ }\href {\doibase 10.1016/S0920-5632(03)02693-8} {\enquote
  {\bibinfo {title} {From short to long scales in the {QCD} vacuum},}\ }
  (\bibinfo {year} {2003}),\ \Eprint {http://arxiv.org/abs/hep-lat/0309006}
  {arXiv:hep-lat/0309006} \BibitemShut {NoStop}%
\bibitem [{\citenamefont {Tomboulis}(2004)}]{Tomboulis:2004rg}%
  \BibitemOpen
  \bibfield  {author} {\bibinfo {author} {\bibfnamefont {E.~T.}\ \bibnamefont
  {Tomboulis}},\ }\href {\doibase 10.1016/j.nuclphysbps.2004.12.018} {\enquote
  {\bibinfo {title} {{RG} decimations and confinement},}\ } (\bibinfo {year}
  {2004}),\ \bibinfo {note} {{QCD} Down Under 2004},\ \Eprint
  {http://arxiv.org/abs/hep-lat/0409019} {arXiv:hep-lat/0409019} \BibitemShut
  {NoStop}%
\bibitem [{\citenamefont {Tomboulis}(2007{\natexlab{b}})}]{Tomboulis2007}%
  \BibitemOpen
  \bibfield  {author} {\bibinfo {author} {\bibfnamefont {E.~T.}\ \bibnamefont
  {Tomboulis}},\ }\href@noop {} {\enquote {\bibinfo {title} {Confinement for
  all values of the coupling in four-dimensional {SU(2)} gauge theory},}\ }
  (\bibinfo {year} {2007}{\natexlab{b}}),\ \Eprint
  {http://arxiv.org/abs/0707.2179} {arXiv:0707.2179 [hep-th]} \BibitemShut
  {NoStop}%
\bibitem [{\citenamefont {Tomboulis}(2009)}]{Tomboulis:2009mpla}%
  \BibitemOpen
  \bibfield  {author} {\bibinfo {author} {\bibfnamefont {E.~T.}\ \bibnamefont
  {Tomboulis}},\ }\href {\doibase 10.1142/S0217732309032307} {\bibfield
  {journal} {\bibinfo  {journal} {Mod. Phys. Lett. A}\ }\textbf {\bibinfo
  {volume} {24}},\ \bibinfo {pages} {2717} (\bibinfo {year}
  {2009})}\BibitemShut {NoStop}%
\bibitem [{\citenamefont {Ito}\ and\ \citenamefont
  {Seiler}(2008)}]{Ito:2008further}%
  \BibitemOpen
  \bibfield  {author} {\bibinfo {author} {\bibfnamefont {K.~R.}\ \bibnamefont
  {Ito}}\ and\ \bibinfo {author} {\bibfnamefont {E.}~\bibnamefont {Seiler}},\
  }\href@noop {} {\enquote {\bibinfo {title} {Further discussion of
  {Tomboulis'} approach to the confinement problem},}\ } (\bibinfo {year}
  {2008}),\ \Eprint {http://arxiv.org/abs/0803.3019} {arXiv:0803.3019 [hep-th]}
  \BibitemShut {NoStop}%
\bibitem [{\citenamefont {Denbleyker}\ \emph {et~al.}(2010)\citenamefont
  {Denbleyker}, \citenamefont {Du}, \citenamefont {Liu}, \citenamefont
  {Meurice},\ and\ \citenamefont {Zou}}]{Denbleyker:2010boundary}%
  \BibitemOpen
  \bibfield  {author} {\bibinfo {author} {\bibfnamefont {A.}~\bibnamefont
  {Denbleyker}}, \bibinfo {author} {\bibfnamefont {D.}~\bibnamefont {Du}},
  \bibinfo {author} {\bibfnamefont {Y.}~\bibnamefont {Liu}}, \bibinfo {author}
  {\bibfnamefont {Y.}~\bibnamefont {Meurice}}, \ and\ \bibinfo {author}
  {\bibfnamefont {H.}~\bibnamefont {Zou}},\ }\href {\doibase
  10.1103/PhysRevLett.104.251601} {\bibfield  {journal} {\bibinfo  {journal}
  {Phys. Rev. Lett.}\ }\textbf {\bibinfo {volume} {104}},\ \bibinfo {pages}
  {251601} (\bibinfo {year} {2010})},\ \Eprint {http://arxiv.org/abs/1005.1993}
  {arXiv:1005.1993 [hep-lat]} \BibitemShut {NoStop}%
\bibitem [{\citenamefont {Bazavov}\ \emph {et~al.}(2009)\citenamefont
  {Bazavov}, \citenamefont {Denbleyker}, \citenamefont {Du}, \citenamefont
  {Meurice}, \citenamefont {Velytsky},\ and\ \citenamefont
  {Zou}}]{Bazavov2009}%
  \BibitemOpen
  \bibfield  {author} {\bibinfo {author} {\bibfnamefont {A.}~\bibnamefont
  {Bazavov}}, \bibinfo {author} {\bibfnamefont {A.}~\bibnamefont {Denbleyker}},
  \bibinfo {author} {\bibfnamefont {D.}~\bibnamefont {Du}}, \bibinfo {author}
  {\bibfnamefont {Y.}~\bibnamefont {Meurice}}, \bibinfo {author} {\bibfnamefont
  {A.}~\bibnamefont {Velytsky}}, \ and\ \bibinfo {author} {\bibfnamefont
  {H.}~\bibnamefont {Zou}},\ }in\ \href@noop {} {\emph {\bibinfo {booktitle}
  {Proceedings of the XXVII International Symposium on Lattice Field Theory
  (LAT2009)}}},\ \bibinfo {series} {PoS}, Vol.\ \bibinfo {volume} {LAT2009}\
  (\bibinfo {year} {2009})\ p.\ \bibinfo {pages} {218},\ \Eprint
  {http://arxiv.org/abs/0910.5785} {arXiv:0910.5785 [hep-lat]} \BibitemShut
  {NoStop}%
\bibitem [{\citenamefont {Bazavov}\ \emph {et~al.}(2012)\citenamefont
  {Bazavov}, \citenamefont {Berg}, \citenamefont {Du},\ and\ \citenamefont
  {Meurice}}]{Bazavov2012}%
  \BibitemOpen
  \bibfield  {author} {\bibinfo {author} {\bibfnamefont {A.}~\bibnamefont
  {Bazavov}}, \bibinfo {author} {\bibfnamefont {B.~A.}\ \bibnamefont {Berg}},
  \bibinfo {author} {\bibfnamefont {D.}~\bibnamefont {Du}}, \ and\ \bibinfo
  {author} {\bibfnamefont {Y.}~\bibnamefont {Meurice}},\ }\href@noop {}
  {\bibfield  {journal} {\bibinfo  {journal} {Phys. Rev. D}\ }\textbf {\bibinfo
  {volume} {85}},\ \bibinfo {pages} {056010} (\bibinfo {year} {2012})},\
  \Eprint {http://arxiv.org/abs/1202.2109} {arXiv:1202.2109 [hep-lat]}
  \BibitemShut {NoStop}%
\bibitem [{\citenamefont {Denbleyker}\ \emph {et~al.}(2014)\citenamefont
  {Denbleyker}, \citenamefont {Liu}, \citenamefont {Meurice}, \citenamefont
  {Qin}, \citenamefont {Xiang}, \citenamefont {Xie}, \citenamefont {Yu},\ and\
  \citenamefont {Zou}}]{Denbleyker2014}%
  \BibitemOpen
  \bibfield  {author} {\bibinfo {author} {\bibfnamefont {A.}~\bibnamefont
  {Denbleyker}}, \bibinfo {author} {\bibfnamefont {Y.}~\bibnamefont {Liu}},
  \bibinfo {author} {\bibfnamefont {Y.}~\bibnamefont {Meurice}}, \bibinfo
  {author} {\bibfnamefont {M.~P.}\ \bibnamefont {Qin}}, \bibinfo {author}
  {\bibfnamefont {T.}~\bibnamefont {Xiang}}, \bibinfo {author} {\bibfnamefont
  {Z.~Y.}\ \bibnamefont {Xie}}, \bibinfo {author} {\bibfnamefont {J.~F.}\
  \bibnamefont {Yu}}, \ and\ \bibinfo {author} {\bibfnamefont {H.}~\bibnamefont
  {Zou}},\ }\href {\doibase 10.1103/PhysRevD.89.016008} {\bibfield  {journal}
  {\bibinfo  {journal} {Phys. Rev. D}\ }\textbf {\bibinfo {volume} {89}},\
  \bibinfo {pages} {016008} (\bibinfo {year} {2014})},\ \Eprint
  {http://arxiv.org/abs/1309.6623} {arXiv:1309.6623 [hep-lat]} \BibitemShut
  {NoStop}%
\bibitem [{\citenamefont {Vall{\'e}e}\ \emph {et~al.}(2026)\citenamefont
  {Vall{\'e}e}, \citenamefont {Kelman}, \citenamefont {Mildenberger},
  \citenamefont {Tura},\ and\ \citenamefont {Emonts}}]{Vallee:2026zze}%
  \BibitemOpen
  \bibfield  {author} {\bibinfo {author} {\bibfnamefont {E.}~\bibnamefont
  {Vall{\'e}e}}, \bibinfo {author} {\bibfnamefont {A.}~\bibnamefont {Kelman}},
  \bibinfo {author} {\bibfnamefont {J.}~\bibnamefont {Mildenberger}}, \bibinfo
  {author} {\bibfnamefont {J.}~\bibnamefont {Tura}}, \ and\ \bibinfo {author}
  {\bibfnamefont {P.}~\bibnamefont {Emonts}},\ }\href@noop {} {\  (\bibinfo
  {year} {2026})},\ \Eprint {http://arxiv.org/abs/2610.06272} {arXiv:2610.06272
  [quant-ph]} \BibitemShut {NoStop}%
\bibitem [{\citenamefont {Zache}\ \emph {et~al.}(2023)\citenamefont {Zache},
  \citenamefont {Gonz{\'a}lez-Cuadra},\ and\ \citenamefont
  {Zoller}}]{Zache:2023dko}%
  \BibitemOpen
  \bibfield  {author} {\bibinfo {author} {\bibfnamefont {T.~V.}\ \bibnamefont
  {Zache}}, \bibinfo {author} {\bibfnamefont {D.}~\bibnamefont
  {Gonz{\'a}lez-Cuadra}}, \ and\ \bibinfo {author} {\bibfnamefont
  {P.}~\bibnamefont {Zoller}},\ }\href {\doibase
  10.1103/PhysRevLett.131.171902} {\bibfield  {journal} {\bibinfo  {journal}
  {Phys. Rev. Lett.}\ }\textbf {\bibinfo {volume} {131}},\ \bibinfo {pages}
  {171902} (\bibinfo {year} {2023})},\ \Eprint
  {http://arxiv.org/abs/2304.02527} {arXiv:2304.02527 [quant-ph]} \BibitemShut
  {NoStop}%
\bibitem [{\citenamefont {Schotte}\ \emph {et~al.}(2019)\citenamefont
  {Schotte}, \citenamefont {Carrasco}, \citenamefont {Vanhecke}, \citenamefont
  {Haegeman}, \citenamefont {Vanderstraeten}, \citenamefont {Verstraete},\ and\
  \citenamefont {Vidal}}]{Schotte:2019cdg}%
  \BibitemOpen
  \bibfield  {author} {\bibinfo {author} {\bibfnamefont {A.}~\bibnamefont
  {Schotte}}, \bibinfo {author} {\bibfnamefont {J.}~\bibnamefont {Carrasco}},
  \bibinfo {author} {\bibfnamefont {B.}~\bibnamefont {Vanhecke}}, \bibinfo
  {author} {\bibfnamefont {J.}~\bibnamefont {Haegeman}}, \bibinfo {author}
  {\bibfnamefont {L.}~\bibnamefont {Vanderstraeten}}, \bibinfo {author}
  {\bibfnamefont {F.}~\bibnamefont {Verstraete}}, \ and\ \bibinfo {author}
  {\bibfnamefont {J.}~\bibnamefont {Vidal}},\ }\href {\doibase
  10.1103/PhysRevB.100.245125} {\bibfield  {journal} {\bibinfo  {journal}
  {Phys. Rev. B}\ }\textbf {\bibinfo {volume} {100}},\ \bibinfo {pages}
  {245125} (\bibinfo {year} {2019})},\ \Eprint
  {http://arxiv.org/abs/1909.06284} {arXiv:1909.06284 [cond-mat.str-el]}
  \BibitemShut {NoStop}%
\bibitem [{\citenamefont {Ardonne}\ and\ \citenamefont
  {Slingerland}(2010)}]{Ardonne_2010}%
  \BibitemOpen
  \bibfield  {author} {\bibinfo {author} {\bibfnamefont {E.}~\bibnamefont
  {Ardonne}}\ and\ \bibinfo {author} {\bibfnamefont {J.}~\bibnamefont
  {Slingerland}},\ }\href {\doibase 10.1088/1751-8113/43/39/395205} {\bibfield
  {journal} {\bibinfo  {journal} {Journal of Physics A: Mathematical and
  Theoretical}\ }\textbf {\bibinfo {volume} {43}},\ \bibinfo {pages} {395205}
  (\bibinfo {year} {2010})}\BibitemShut {NoStop}%
\bibitem [{\citenamefont {Hayata}\ \emph {et~al.}(2026)\citenamefont {Hayata},
  \citenamefont {Hidaka},\ and\ \citenamefont {Kikuchi}}]{Hayata:2026rmv}%
  \BibitemOpen
  \bibfield  {author} {\bibinfo {author} {\bibfnamefont {T.}~\bibnamefont
  {Hayata}}, \bibinfo {author} {\bibfnamefont {Y.}~\bibnamefont {Hidaka}}, \
  and\ \bibinfo {author} {\bibfnamefont {Y.}~\bibnamefont {Kikuchi}},\ }\href
  {\doibase 10.1103/vlpv-n8dy} {\bibfield  {journal} {\bibinfo  {journal}
  {Phys. Rev. Res.}\ }\textbf {\bibinfo {volume} {8}},\ \bibinfo {pages}
  {033137} (\bibinfo {year} {2026})},\ \Eprint
  {http://arxiv.org/abs/2601.13530} {arXiv:2601.13530 [hep-lat]} \BibitemShut
  {NoStop}%
\bibitem [{\citenamefont {Nakayama}\ and\ \citenamefont
  {Takeda}(2026)}]{Nakayama:2026fqz}%
  \BibitemOpen
  \bibfield  {author} {\bibinfo {author} {\bibfnamefont {K.}~\bibnamefont
  {Nakayama}}\ and\ \bibinfo {author} {\bibfnamefont {S.}~\bibnamefont
  {Takeda}},\ }\href@noop {} {\  (\bibinfo {year} {2026})},\ \Eprint
  {http://arxiv.org/abs/2610.02394} {arXiv:2610.02394 [hep-lat]} \BibitemShut
  {NoStop}%
\bibitem [{\citenamefont {Itou}\ and\ \citenamefont
  {Okubo}(2026)}]{Itou:2026izj}%
  \BibitemOpen
  \bibfield  {author} {\bibinfo {author} {\bibfnamefont {E.}~\bibnamefont
  {Itou}}\ and\ \bibinfo {author} {\bibfnamefont {T.}~\bibnamefont {Okubo}},\
  }\href@noop {} {\  (\bibinfo {year} {2026})},\ \Eprint
  {http://arxiv.org/abs/2611.13852} {arXiv:2611.13852 [hep-lat]} \BibitemShut
  {NoStop}%
\bibitem [{\citenamefont {Yao}(2026)}]{Yao:2026rya}%
  \BibitemOpen
  \bibfield  {author} {\bibinfo {author} {\bibfnamefont {X.}~\bibnamefont
  {Yao}},\ }\href {\doibase 10.1103/64qx-5xts} {\bibfield  {journal} {\bibinfo
  {journal} {Phys. Rev. D}\ }\textbf {\bibinfo {volume} {114}},\ \bibinfo
  {pages} {094507} (\bibinfo {year} {2026})},\ \Eprint
  {http://arxiv.org/abs/2608.16783} {arXiv:2608.16783 [hep-lat]} \BibitemShut
  {NoStop}%
\bibitem [{\citenamefont {Az-zahra}\ \emph {et~al.}(2026)\citenamefont
  {Az-zahra}, \citenamefont {Takeda},\ and\ \citenamefont
  {Yamazaki}}]{Az-zahra:2026tpn}%
  \BibitemOpen
  \bibfield  {author} {\bibinfo {author} {\bibfnamefont {F.~I.}\ \bibnamefont
  {Az-zahra}}, \bibinfo {author} {\bibfnamefont {S.}~\bibnamefont {Takeda}}, \
  and\ \bibinfo {author} {\bibfnamefont {T.}~\bibnamefont {Yamazaki}},\ }\href
  {\doibase 10.1103/zhq7-swns} {\bibfield  {journal} {\bibinfo  {journal}
  {Phys. Rev. D}\ }\textbf {\bibinfo {volume} {114}},\ \bibinfo {pages}
  {074501} (\bibinfo {year} {2026})},\ \Eprint
  {http://arxiv.org/abs/2606.22321} {arXiv:2606.22321 [hep-lat]} \BibitemShut
  {NoStop}%
\bibitem [{\citenamefont {Itatani}\ \emph {et~al.}(2026)\citenamefont
  {Itatani}, \citenamefont {Tsuji},\ and\ \citenamefont
  {Hashimoto}}]{spectral}%
  \BibitemOpen
  \bibfield  {author} {\bibinfo {author} {\bibfnamefont {S.}~\bibnamefont
  {Itatani}}, \bibinfo {author} {\bibfnamefont {R.}~\bibnamefont {Tsuji}}, \
  and\ \bibinfo {author} {\bibfnamefont {S.}~\bibnamefont {Hashimoto}},\
  }\href@noop {} {\enquote {\bibinfo {title} {Resolving vector-current spectral
  functions with singular value decomposition},}\ } (\bibinfo {year} {2026}),\
  \bibinfo {note} {talk given at Lattice 2026}\BibitemShut {NoStop}%
\end{thebibliography}
%

\section*{Appendix: details about Fig. \ref{fig:b1}}
\subsection{Strong coupling}
The relative weight of inserting vertical lines with quantum number $|1,m\rangle$ is $\frac{1}{3}\beta-\frac{1}{45}\beta^3 +\dots$ from the expansion of the modified spherical Bessel functions. The degeneracy of the one site triplets can be lifted by single hopping which can be diagonalized using Fourier modes. This results in a 
$\frac{2}{9} \beta^2$ term. Similarly, two hoppings generate a $\frac{2}{27} \beta^3$ term. Adding these terms, we obtain
\begin{equation}
\frac{\lambda_1}{\lambda_0}\simeq \frac{1}{3}\beta-\frac{1}{45}\beta^3 +\frac{2}{9} \beta^2+\frac{2}{27} \beta^3+\dots
\end{equation}
Factoring out the leading term, taking the log of the expression and expanding up to order $\beta^2$, we recover $m_{gap}\simeq -\ln\frac{\beta}{3} -\frac{2}{3}\beta+\frac{1}{15}\beta^2\dots$ as in  Eq. (\ref{eq:sc}). 
\subsection{Weak coupling}
Caracciolo et al.~\cite{Caracciolo1995} used three-loop running and set the
constant of proportionality with the Bethe ansatz~\cite{HMN1990}:
\begin{equation}
1/m_{gap}=\xi=C\,\frac{e^{2\pi\beta}}{2\pi\beta}\left[1-\frac{a_1}{\beta}+O(\beta^{-2})\right],
\label{eq:o3-xi}
\end{equation}
with
\begin{equation}
C=\frac{e^{1-\pi/2}}{2^{5/2}\cdot 8}\simeq0.0125,\qquad a_1\simeq0.091 .
\label{eq:o3-const}
\end{equation}

\subsection{Monte Carlo}
The gap can also be estimated from  Monte Carlo studies on an $L\times L$ lattice with periodic boundary conditions. 
We define the row magnetization
$\vec S(\tau)=\sum_{\bf x} \vec \sigma_{({\bf x,}\tau)}$ and the zero-momentum correlator 
\begin{equation}
G(\tau)=\frac{1}{L^2}\,\big\langle \vec S(0)\cdot \vec S(\tau)\big\rangle .
\end{equation}
The row magnetization applied on the vacuum creates states with O(3) spin-1 and zero momentum.
The first excited state dominates and neglecting other
excited-state contamination, the following fit can be used 
to estimate the gap $m_{gap}$
\begin{equation}
G(\tau)=A\cosh\!\big(m_{gap}\,(\tau-L/2)\big).
\end{equation}
For more details see \cite{Wolff1990}. 

\end{document}